\documentclass[journal,twoside,web]{ieeecolor}
\usepackage{generic}
\usepackage{comment}
\usepackage{calc,amsfonts,amssymb,amsmath,bm,url,color,theorem,graphicx,cite}
\usepackage{psfrag,subfigure,float}
\usepackage{multirow,subfigure,amsmath,epsfig,amsfonts,amssymb,graphics,psfrag,theorem,calc,subfigure,url,bm,cite}
\usepackage{stfloats}  

\usepackage{algorithm,algorithmic}
\usepackage{diagbox}
\usepackage[font=small]{caption}
\usepackage{hhline}
\usepackage{caption}
\usepackage{bbding}
\usepackage{booktabs}
\usepackage{textcomp}
\usepackage{threeparttable}
\usepackage{graphicx}
\usepackage{multirow}
\usepackage{makecell}
\usepackage{booktabs}

\usepackage{tikz}
\definecolor{subsectioncolor}{rgb}{0,0,0}
\makeatletter
\if@web
  \definecolor{nblue}{rgb}{0,0.263,0.576}
  \definecolor{mblue}{rgb}{0.075,0.541,0.855}
\else
  \definecolor{nblue}{cmyk}{0,0,0,1}
  \definecolor{mblue}{cmyk}{0,0,0,1}
\fi
\makeatother
\usetikzlibrary{quantikz}
\usepackage{mathtools}

\def\blue{\color{black}}

\usepackage{colortbl}

\makeatletter
\def\multilimits@{\bgroup
	\Let@
	\restore@math@cr
	\default@tag
	\baselineskip\fontdimen10 \scriptfont\tw@
	\advance\baselineskip\fontdimen12 \scriptfont\tw@
	\lineskip\thr@@\fontdimen8 \scriptfont\thr@@
	\lineskiplimit\lineskip
	\vbox\bgroup\ialign\bgroup\hfil$\m@th\scriptstyle{##}$\hfil\crcr}
\def\Sb{_\multilimits@}
\def\endSb{\crcr\egroup\egroup\egroup}
\makeatother

{\begin{list}{}%
		{\setlength{\rightmargin}{0pc}%
			\setlength{\leftmargin}{1pc} }} %
	{\end{list}}

\newlength{\twidth}
\definecolor{orange}{RGB}{255,107,0}
\def\blue{\color{black}}

\def\green{\color{black}}

\newtheorem{Lemma}{Lemma}

\theorembodyfont{\rmfamily}

{\begin{list}{}{
			\settowidth{\labelwidth}{\mbox{\textnormal{#1}}}%
			\setlength{\leftmargin}{\labelwidth+\labelsep}}}%
	{\end{list}}

\newcommand\bA{\ensuremath{{\bm A}}}

\newcommand\bI{\ensuremath{{\bm I}}}

\newcommand\bS{\ensuremath{{\bm S}}}

\newcommand\bX{\ensuremath{{\bm X}}}

\newcommand\ba{\ensuremath{{\bm a}}}

\newcommand\bs{\ensuremath{{\bm s}}}

\newcommand\bu{\ensuremath{{\bm u}}}
\newcommand\bv{\ensuremath{{\bm v}}}

\newcommand\bx{\ensuremath{{\bm x}}}

\definecolor{orange}{RGB}{255,107,0}
\def\blue{\color{black}}

\def\green{\color{black}}

\makeatletter
\@ifpackageloaded{natbib}{}{\let\NAT@parse\undefined}
\makeatother
\usepackage{hyperref}
\hypersetup{colorlinks=true,linkcolor=blue,citecolor=blue,urlcolor=blue}
\providecommand{\refname}{References}
\usepackage{etoolbox}
\makeatletter
\patchcmd{\thebibliography}{\itemsep 0pt plus pt\relax}{\itemsep 0pt plus 0pt\relax}{}{\PackageError{GeoQuanAD}{Bibliography compatibility patch failed}{Check the supplied ieeecolor.cls.}}
\patchcmd{\ps@titlepagestyle}{\includegraphics[scale=.65]{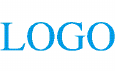}}{\includegraphics[width=\logowidth]{logo.pdf}}{}{\PackageError{GeoQuanAD}{Title-page compatibility patch failed}{Check the supplied ieeecolor.cls.}}
\expandafter\patchcmd\csname\string\biography\endcsname{\vskip \@IEEEBIOskipN plus 1fil minus 0\baselineskip}{\vskip \@IEEEBIOskipN\relax}{}{\PackageError{GeoQuanAD}{Biography compatibility patch failed}{Check the supplied ieeecolor.cls.}}
\makeatother

\makeatletter
\let\GeoQuanADoriginalbibliography\thebibliography
\renewcommand{\thebibliography}[1]{%
  \par\addvspace{1.5ex}%
  {\centering\normalfont\footnotesize\sffamily\color{nblue}REFERENCES\par}%
  \nobreak\vskip 0.5ex\relax
  \let\GeoQuanADsavedsection\section
  \def\section{\@ifstar{\@gobble}{\GeoQuanADsavedsection}}%
  \GeoQuanADoriginalbibliography{#1}%
  \let\section\GeoQuanADsavedsection
}
\makeatother

\makeatletter
\providecommand{\bstctlcite}[1]{\if@filesw\immediate\write\@auxout{\string\citation{#1}}\fi}
\makeatother
\begin{document}
\bstctlcite{GeoQuanADTMIReferenceStyle}

\title{Alzheimer’s Disease Detection from Resting-State fMRI via\\Individualized Geometric Source Separation\\and Quantum Spatiotemporal Learning
}

\author{Chia-Hsiang Lin,~\IEEEmembership{Senior Member,~IEEE}, Shih-Min Hsu,~\IEEEmembership{Student Member,~IEEE}, and Ya-Ning Chang, for the Alzheimer's Disease Neuroimaging Initiative\textsuperscript{*}
%
\thanks{This work was supported in part by the National Science and Technology Council (NSTC), Taiwan, under Grant~115-2425-H-006-005 and through its 2030 Cross-Generation Young Scholars Program under Grant~115-2628-E-006-001, by the Ministry of Education, Taiwan, through the University Academic Alliance in Taiwan (UAAT) under Grant~H113-A-235, and by a Google Research Grant Award.
We thank the National Center for Theoretical Sciences (NCTS) and the National Center for High-performance Computing (NCHC) for providing the computing resources. The National Institute on Aging funded ADNI data collection and sharing (NIH Grant U19AG024904; grantee: Northern California Institute for Research and Education; see \href{https://adni.loni.usc.edu/wp-content/themes/adni_2023/documents/ADNI_Data_Use_Agreement.pdf}{ADNI sponsors}). \textsuperscript{*}ADNI investigators designed or implemented ADNI or provided data (\href{https://adni.loni.usc.edu/wp-content/uploads/how_to_apply/ADNI_Acknowledgement_List.pdf}{investigator list}). The authors analyzed the data and wrote the article.}
\thanks{\textit{(Corresponding authors: Chia-Hsiang Lin; Ya-Ning Chang.)}}
\thanks{C.-H. Lin is with the Department of Electrical Engineering, National Cheng Kung University, Tainan, Taiwan (R.O.C.) (e-mail: chiahsiang.steven.lin@gmail.com).}
\thanks{S.-M. Hsu is with the Institute of Computer and Communication Engineering, Department of Electrical Engineering, National Cheng Kung University, Tainan, Taiwan (R.O.C.) (e-mail: q38134015@gs.ncku.edu.tw).}
\thanks{Y.-N. Chang is with the Miin Wu School of Computing, National Cheng Kung University, Tainan, Taiwan (R.O.C.) (e-mail: yaningchang@gs.ncku.edu.tw).
}
 }
\maketitle

\begin{abstract}
\color{black}
Timely detection of Alzheimer's disease (AD) can support earlier treatment evaluation. Resting-state functional magnetic resonance imaging (rs-fMRI) reveals how activity in distant brain regions fluctuates together, a pattern that can change in AD. To model these interactions for AD detection, we propose GeoQuanAD, which complements local convolutional feature extraction by coupling encoded spatiotemporal features through quantum entanglement. We term this approach entanglement-enabled global understanding (EEGU). 
However, direct encoding of high-dimensional rs-fMRI exceeds the qubit budget of noisy intermediate-scale quantum devices. To enable EEGU with compact full-scan features, GeoQuanAD first applies two-stage dimensionality reduction to bypass direct factorization of a large voxel covariance matrix, then uses individualized geometric blind source separation to retain functional information in voxel-wise source maps and their paired time courses.
This design also addresses a common challenge in high-dimensional medical imaging with limited training data, retaining discriminative individual patterns without a group-derived basis. Mean accuracy on Alzheimer's Disease Neuroimaging Initiative data was 95\% for Philips and 85\% for Siemens. Exploratory SHapley Additive exPlanations analysis mapped voxel-wise attributions to anatomical brain regions to support interpretation. Source code is at \url{https://github.com/IHCLab/GeoQuanAD}.
\end{abstract}
\vspace{-.1cm}
\noindent\begin{minipage}{\columnwidth}
\begin{IEEEkeywords}
fMRI,
blind source separation, 
convex geometry, 
global image understanding,
high-dimensional PCA,
quantum image processing, 
quantum deep learning.
\end{IEEEkeywords}
\end{minipage}
\par

\section{Introduction}

{\blue
Alzheimer's disease (AD) is a progressive neurodegenerative disorder whose initial symptoms can be subtle. Amyloid-targeting therapies such as donanemab can slow clinical decline in eligible patients with confirmed amyloid pathology at the mild cognitive impairment or mild dementia stage, making timely recognition and assessment important~\cite{Donanemab,FDAKisunla2024,alzheimers2024facts}. By capturing spontaneous fluctuations in the blood oxygen level-dependent (BOLD) signal, resting-state functional magnetic resonance imaging (rs-fMRI) provides information about brain function that complements anatomical information from structural magnetic resonance imaging (i.e., sMRI)~\cite{raimondo2021advances}. Functional connectivity changes have been reported across the AD spectrum, including during early amyloid accumulation when structural measures may show no clear atrophy pattern~\cite{Sheline2010Amyloid,damoiseaux2012functional,palmqvist2017earliestamyloid,hahn2019earliestamyloid}. Prior studies have used rs-fMRI features to distinguish clinical groups, including AD and cognitively normal controls (NC), and to estimate dementia risk, illustrating the value of rs-fMRI for assessing AD-related functional changes~\cite{ereira2024early,sarraf2016deep,han2024early}. However, scanner time and head motion can limit the availability of usable rs-fMRI data~\cite{raimondo2021advances}.
}

\begin{figure*}[t]
\centering
\includegraphics[width=0.86\textwidth]{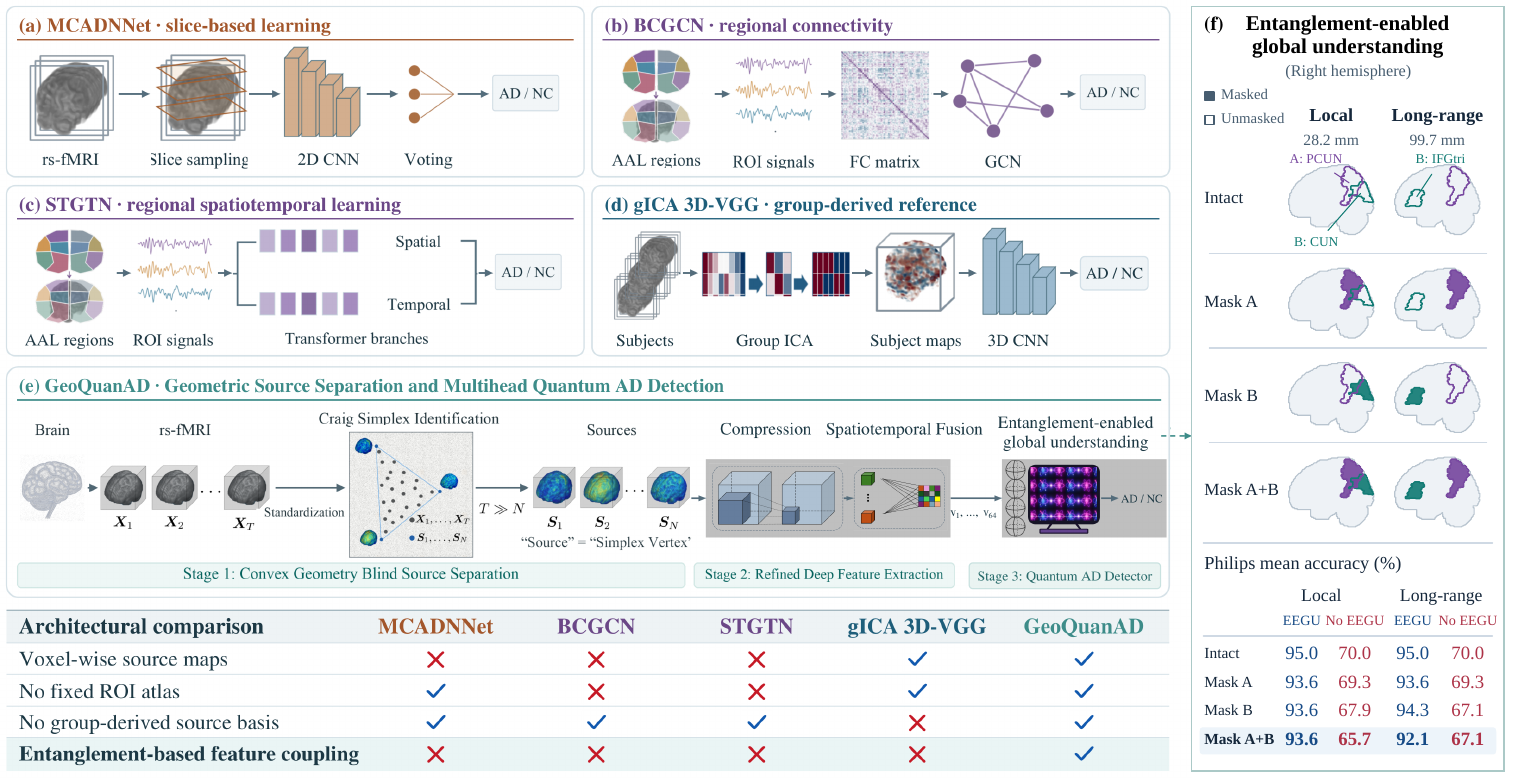}
\caption{{\blue Data processing in five AD detection pipelines and an illustration of entanglement-enabled global understanding (EEGU). (a) MCADNNet~\cite{sarraf2019mcadnnet} converts rs-fMRI volumes into 2D slices for a CNN. (b) BCGCN~\cite{alorf2022multi} builds connectivity graphs from AAL regional signals. (c) STGTN~\cite{he2024spatiotemporal} models spatiotemporal relationships among AAL regions. (d) gICA 3D-VGG~\cite{duc20203d} uses subject-specific spatial maps derived from group ICA. (e) GeoQuanAD uses blind source separation (BSS) to estimate voxel-wise source maps and their paired time courses. We realize EEGU by using entangling operators to couple features encoded from the source maps and their paired time courses. (f) At inference, the same regional mask is applied to each of the ten spatial source maps, while their paired time courses remain fixed. No EEGU denotes the detector without quantum entanglement. With EEGU, joint masking produces a larger accuracy drop for the distant pair than for the nearby pair. See Appendix~\ref{app:implementation} for the masking protocol.}}
\label{fig:flowAD}
\label{fig:representation_comparison}
\end{figure*}

Learning from high-dimensional rs-fMRI calls for tractable inputs that retain AD-related functional patterns. Brain anatomy shapes large-scale patterns of functional activity~\cite{pang2023geometric}. Connectivity can change differently across distant brain regions~\cite{damoiseaux2012functional}, motivating joint analysis. Fig.~\ref{fig:flowAD} compares their source representations, spatial references, and feature coupling. MCADNNet learns features from individual 2D slices rather than voxel-wise source maps and combines only the slice-level decisions by voting, leaving cross-slice feature interactions unmodeled [Fig.~\ref{fig:flowAD}(a)]~\cite{sarraf2019mcadnnet}. BCGCN and STGTN model regional connectivity and spatiotemporal relationships, respectively, using averages from the fixed Automated Anatomical Labeling (AAL) atlas, which removes voxel-level variation within each region [Fig.~\ref{fig:flowAD}(b) and (c)]~\cite{alorf2022multi,he2024spatiotemporal}. Spatial independent component analysis (ICA) represents voxel time series by source maps and time courses~\cite{TMIICA,TMIICA2,TMIearly}. The group ICA (gICA) 3D-VGG pipeline retains voxel-wise maps using a shared source basis [Fig.~\ref{fig:flowAD}(d)]~\cite{duc20203d}, but this shared basis can yield less accurate individual maps when source locations vary substantially across subjects~\cite{allen2012gicaVariability}.

{\blue
Slice boundaries, atlas averaging, and shared source bases each constrain which subject-specific functional patterns are available for modeling interactions across distant brain regions. To capture such distributed patterns, we propose the geometry-quantum AD detection (GeoQuanAD) framework, which differs from the other methods in Fig.~\ref{fig:flowAD} by using entanglement-based feature coupling. We refer to this modeling concept as entanglement-enabled global understanding (EEGU) and realize it in the quantum detector through entangling operators that couple encoded spatiotemporal features from the full scan [see Fig.~\ref{fig:flowAD}(e) and (f)]. Yet directly encoding high-dimensional voxel time series is impractical within the limited qubit budget of noisy intermediate-scale quantum (NISQ) devices~\cite{GQPreskill2018}. The quantum detector therefore needs a compact input that still represents functional activity across the scan. We first make voxel-wise decomposition tractable through two-stage dimensionality reduction, avoiding direct factorization of the large voxel covariance matrix. In light of evidence that brain geometry shapes large-scale patterns of functional activity~\cite{pang2023geometric}, we take a geometric approach to representing rs-fMRI. Specifically, GeoQuanAD applies individualized convex geometry-based blind source separation (BSS) to each subject's reduced observations to estimate voxel-wise source maps and paired temporal activity. Geometric BSS separates sources without assuming spatial independence. When few rs-fMRI scans are available, individualized BSS estimates sources from each subject's own scan rather than fitting a shared basis across the cohort. This preserves individual functional patterns that a shared basis may attenuate, giving the detector access to discriminative information. Our contributions are as follows:

\begin{list}{\textbullet}{\setlength{\leftmargin}{1em}\setlength{\labelsep}{0.35em}\setlength{\labelwidth}{0.65em}\setlength{\itemsep}{1pt}\setlength{\parsep}{0pt}\setlength{\topsep}{2pt}\setlength{\partopsep}{0pt}}
\item \emph{EEGU for AD detection.} We introduce EEGU to model distributed functional changes by coupling encoded features through quantum entanglement (Section~\ref{sec:stage3}). Entangling gates improved accuracy in both cohorts (Section~\ref{sec:Ablation}).

\item \emph{Individualized geometric source separation.} AD Craig simplex identification (AD-CSI)~\cite{CVXbookCLL2016} uses two-stage dimensionality reduction to bypass costly covariance factorization in high-dimensional medical imaging (Section~\ref{sec:stage1}). With limited training data, GeoQuanAD achieved the highest mean detection accuracy among the compared methods in both cohorts (Table~\ref{tab:geoquanad_peer_comparison}).

\item \emph{Anatomical interpretation.} We use exploratory SHapley Additive exPlanations (SHAP) to trace voxel-wise contributions to the AD score back to anatomical regions across subjects with individually estimated sources (Section~\ref{shapinterpre}).
\end{list}
}

\section{The Proposed GeoQuanAD Method for Individualized Source Separation}\label{Proposed}

{\green
The proposed GeoQuanAD framework consists of three stages, as illustrated in Fig. \ref{fig:flowAD}(e), and its complete processing pipeline is summarized in Algorithm \ref{alg:GeoQuanAD}.
In Stage 1 (Section~\ref{sec:stage1}), we perform convex geometry (CG)-based BSS using AD-CSI. The algorithm decomposes each subject's rs-fMRI data into estimated voxel-wise brain source maps $\hat{\bS}$ and paired temporal activity $\hat{\bA}$.
The subsequent deep spatiotemporal feature analysis is presented in Section \ref{sec:stage2}, where the geometry sources are spatially compressed and encoded by the temporal information encoding module (TiEM) using $\hat{\bA}$, followed by global feature fusion to obtain compact features for quantum processing.
Stage~3 (Section~\ref{sec:stage3}) implements EEGU with a multihead highly entangled quantum deep network (QUEEN). Its heads couple encoded spatiotemporal features, and their measurements are fused into the AD probability score $p$.

\noindent\emph{Notation.} The superscript $\mathsf T$ denotes transposition, $\otimes$ denotes the Kronecker product, and $\bm 1_V\in\mathbb R^V$ is the all-ones vector over the $V$ voxels. For a scalar $u$, $(u)^+\triangleq\max\{u,0\}$ denotes its positive part.
}

\suppressfloats[t]\begin{algorithm}[t]
\caption{The Proposed GeoQuanAD Algorithm}
\label{alg:GeoQuanAD}
{
\raggedright
\noindent\emph{Given:} One subject's rs-fMRI matrix $\bX$, source count $N$, and trained network parameters.\par
\begin{algorithmic}[1]
\item[] \emph{Stage 1: AD-CSI}
\STATE Standardize volumes using Lemma~\ref{thm:CGrelation}; apply Gram-Schmidt via \eqref{eq:DR1}.
\STATE Apply PCA to obtain $\widetilde{\bx}''_t\in\mathbb R^{N-1}$ and the affine map $({\bf C},{\bf d})$ via \eqref{eq:DR2} and \eqref{eq:DRall}.
\STATE Select provisional vertices by SPA. Estimate facet normals and offsets via \eqref{eq:adcsifacetnormal}, \eqref{eq:adcsi-near-facet}, and \eqref{eq:adcsisupport}.
\STATE Intersect facets at offsets $\bar h_n$. Lift the vertices to $\hat{\bS}$ via \eqref{eq:adcsivertexlift} and estimate $\hat{\bA}$ via \eqref{eq:adcsitemporal}.
\item[] \emph{Stage 2: Deep spatiotemporal feature analysis}
\STATE Use the shared 3D-CNN to compress each $\hat{\bs}_n$ into $\mathbf F_n\in\mathbb R^{8\times8\times8}$ (Fig.~\ref{fig:DEEParchitecture}).
\STATE Apply TiEM to the Kronecker product $\hat{\ba}_n\otimes\mathbf F_n$ to obtain $\bu_n$ (Fig.~\ref{fig:DEEParchitecture}).
\STATE Fuse $\bu_n$ into $\bv_1,\ldots,\bv_{64}\in\mathbb R^4$ (Fig.~\ref{fig:DEEParchitecture}).
\item[] \emph{Stage 3: Quantum multihead AD detection}
\STATE Encode each $\bv_i$ with one $R_Y$ gate per qubit in its QUEEN head [Fig.~\ref{fig:QNN}(a), Table~\ref{tab:common_qu_gate}].
\STATE In each head, apply trained $R_X$ and $R_Z$ gates before and after four circulant CRX modules (Fig.~\ref{fig:QNN}).
\STATE Obtain four Pauli-X expectations per head. Fuse the 256 measurements with fully connected layers and apply sigmoid (Section~\ref{sec:stage3}).
\end{algorithmic}
\noindent\emph{Output:} AD detection score $p$.
}
\end{algorithm}

\subsection{CG-Based Blind Source Separation}\label{sec:stage1}

For each subject, we estimate voxel-wise source maps and their paired temporal activity from that subject's rs-fMRI scan. We apply an unsupervised convex-geometric algorithm~\cite{CVXbookCLL2016} to estimate these individualized representations.

Mathematically, given the rs-fMRI data $\mathbf{X}_1,\dots,\mathbf{X}_T\in\mathbb{R}^{H\times W\times L}$ ($L$-layer brain scans of one subject, each composed of $H\times W$ voxels), we aim to detect whether the subject has suffered from AD or not.
Just like ICA, we assume that each $\mathbf{X}_t$ is a mixture of $N$ underlying sources $\mathbf{S}_1,\dots,\mathbf{S}_N\in\mathbb{R}^{H\times W\times L}$ (functional networks).
Unlike ICA, we do not assume the source independence.
The signal model of rs-fMRI data can thus be concisely represented as
\begin{equation}\label{eq:XisSA}
\bX=\bS\bA\in\mathbb{R}^{V\times T},
\end{equation}
where $V=HWL$ is the number of voxels,
$\bX\triangleq [\bx_1,\cdots,\bx_T]$ is the data matrix ($\bx_t$: vectorization of $\mathbf{X}_t$),
$\bS\triangleq [\bs_1,\cdots,\bs_N]\in\mathbb{R}^{V\times N}$ is the source matrix ($\bs_n$: vectorization of $\mathbf{S}_n$), and $\bA\triangleq [\ba_1,\dots,\ba_N]^T\in\mathbb{R}^{N\times T}$ is the mixing matrix with $\ba_n\in\mathbb{R}^T$ characterizing the time activity of the $n$th source. The entry $a_{nt}$ is the modeled mixing weight of source $n$ in volume $t$, where $1\leq n\leq N$ and $1\leq t\leq T$.

Stage~1 estimates the voxel-wise source maps and their paired temporal activity from $\bX$; both are used in the subsequent stages (Fig. \ref{fig:flowAD}).
This BSS stage has two advantages.
First, $N$ (about ten) is much smaller than $T$ (several hundreds), making the analysis of $\bS$ more computationally light (than $\bX$), echoing the trend of ``lightweight AI''.
Second, AD detection from the brain functional networks (i.e., $\bS$) is intuitively more straightforward and interpretable, echoing the trend of ``interpretable AI''.

We customize a CG algorithm to conduct this specific BSS task for AD detection.
After standardization, the rs-fMRI observations lie in the simplex whose vertices represent the standardized brain sources, under the conditions of the following lemma:

\begin{Lemma}\label{thm:CGrelation}
Assume that the voxel sums $\bm 1_V^T\bs_n$ and $\bm 1_V^T\bx_t$ are nonzero, the normalized weights $a_{nt}(\bm 1_V^T\bs_n)/(\bm 1_V^T\bx_t)$ are nonnegative for every source and volume, and the standardized sources defined below are affinely independent. Then
\begin{equation}\label{eq:CVXstructure}
\widetilde{\bx}_1,\dots,\widetilde{\bx}_T \in \textrm{\rm conv}\{ \widetilde{\bs}_1,\dots,\widetilde{\bs}_N \},
\end{equation}
where $\widetilde{\bx}_t\triangleq \frac{\bx_t}{ {\bm 1}_V^T \bx_t}$ and $\widetilde{\bs}_n\triangleq \frac{\bs_n}{ {\bm 1}_V^T \bs_n}$ are the standardized data and sources, respectively.
The notation $\textrm{\rm conv}\{ \cdot \}$ denotes the convex hull, which is here a simplex \cite{CVXbookCLL2016}.
In other words, the brain source simplex $\textrm{\rm conv}\{ \widetilde{\bs}_1,\dots,\widetilde{\bs}_N \}$ contains all the rs-fMRI data points $\widetilde{\bx}_t$ (Fig. \ref{fig:flowAD}).
\hfill
$\square$
\end{Lemma}

{\blue Appendix~\ref{app:adcsi} gives the proof.}
According to \eqref{eq:CVXstructure}, we aim at recovering the sources $\widetilde{\bs}_1,\dots,\widetilde{\bs}_N$ from the simplex-structured data (SSD) $\widetilde{\bX}=[ \widetilde{\bx}_1,\dots,\widetilde{\bx}_T ]$.
There are well developed source recovery algorithms for SSD \cite{MVIE}, but they are not directly applicable owing to the very large dimensionality of $V$ in rs-fMRI data.

Inspired by the hyperplane-based Craig simplex identification (HyperCSI) algorithm \cite{HyperCSI}, originally developed for hyperspectral satellite image processing, we develop AD-CSI to recover the sources $\widetilde{\bs}_1,\dots,\widetilde{\bs}_N$ from the rs-fMRI data $\widetilde{\bX}=[ \widetilde{\bx}_1,\dots,\widetilde{\bx}_T ]$.
{\green
We set $N=10$ empirically.
}

{\green
Given the standardized rs-fMRI data $\widetilde{\bX}=[ \widetilde{\bx}_1,\dots,\widetilde{\bx}_T ]$, we first compute the $T-1$ vectors $\bu_1=\widetilde{\bx}_1-\widetilde{\bx}_T,\dots,\bu_{T-1}=\widetilde{\bx}_{T-1}-\widetilde{\bx}_T$.
The Gram-Schmidt algorithm gives an orthonormal basis for the span of these differences. Write the basis matrix in the full-rank case as ${\bf C}_1\in\mathbb{R}^{V\times(T-1)}$, and we define ${\bf d}_1\triangleq\frac{1}{T}(\widetilde{\bx}_1+\cdots+\widetilde{\bx}_T)\in\mathbb{R}^{V}$ as the mean of the standardized data.
The first dimension-reduction relation is
\begin{equation}\label{eq:DR1}
\widetilde{\bx}_t
=
{\bf C}_1\widetilde{\bx}'_t+{\bf d}_1\in\mathbb{R}^{V},
\end{equation}
where $\widetilde{\bx}'_t\in\mathbb{R}^{T-1}$ is the first dimension-reduction result. Its coordinates are $\widetilde{\bx}'_t={\bf C}_1^{\mathsf T}(\widetilde{\bx}_t-{\bf d}_1)$.
This coordinate change is lossless because the centered volumes lie in the span of the differences. If there are fewer than $T-1$ independent differences, an orthonormal completion adds only directions with zero data coordinates.
Since $\widetilde{\bx}'_1,\dots,\widetilde{\bx}'_T$ are now in the much lower-dimensional space $\mathbb{R}^{T-1}$, PCA can be applied to obtain an orthonormal basis ${\bf C}_2\in\mathbb{R}^{(T-1)\times(N-1)}$ and ${\bf d}_2=\frac{1}{T}(\widetilde{\bx}'_1+\cdots+\widetilde{\bx}'_T)$, satisfying
\begin{equation}\label{eq:DR2}
\widetilde{\bx}'_t
\approx
{\bf C}_2\widetilde{\bx}''_t+{\bf d}_2\in\mathbb{R}^{T-1},
\end{equation}
where $\widetilde{\bx}''_t\in\mathbb{R}^{N-1}$ is the second dimension-reduction result. The columns of ${\bf C}_2$ are the leading $N-1$ principal directions and ${\bf d}_2$ is the mean in the first reduced space. These coordinates are used to fit the source simplex. Its coordinates are $\widetilde{\bx}''_t={\bf C}_2^{\mathsf T}(\widetilde{\bx}'_t-{\bf d}_2)$.
The two stages can be combined as
\begin{equation}\label{eq:DRall}
\widetilde{\bx}_t
=
{\bf C}_1\widetilde{\bx}'_t+{\bf d}_1
\approx
{\bf C}\widetilde{\bx}''_t+{\bf d}\in\mathbb{R}^{V},
\end{equation}
where ${\bf C}={\bf C}_1{\bf C}_2\in\mathbb{R}^{V\times(N-1)}$ and ${\bf d}={\bf C}_1{\bf d}_2+{\bf d}_1\in\mathbb{R}^{V}$.
The first stage requires no eigendecomposition (EVD), while the second-stage PCA only involves an EVD of a $(T-1)\times(T-1)$ matrix, making the dimension reduction computationally feasible for high-dimensional rs-fMRI data.
{\blue Large system matrices likewise arise in tomography, where compression of the imaging operator reduces computational cost~\cite{hu2026systemMatrix}.}
}

{
\paragraph*{Facet estimation}
Let $\mathcal X\triangleq\{\widetilde{\bx}''_1,\ldots,\widetilde{\bx}''_T\}$ collect the reduced observations in \eqref{eq:DRall}. The true vertex $\boldsymbol\alpha_n\triangleq{\bf C}^{\mathsf T}(\widetilde{\bs}_n-{\bf d})\in\mathbb R^{N-1}$ is the standardized source map $\widetilde{\bs}_n$ in reduced coordinates. Following HyperCSI~\cite{HyperCSI}, we initialize facet estimation with $N$ provisional vertices $\tilde{\boldsymbol\alpha}_1,\ldots,\tilde{\boldsymbol\alpha}_N$ selected from $\mathcal X$ by the successive projection algorithm (SPA)~\cite{SPA}. For facet $n$, opposite $\boldsymbol\alpha_n$, Appendix~\ref{app:adcsi} uses the initial normal $\tilde{\bf b}_n$ to select nearby observations and compute the refined outward normal $\hat{\bf b}_n\in\mathbb R^{N-1}$. Its supporting offset is
\begin{equation}\label{eq:adcsisupport}
\hat h_n\triangleq\max_{1\leq t\leq T}\hat{\bf b}_n^{\mathsf T}\widetilde{\bx}''_t,
\end{equation}
where $\hat h_n$ is the minimum offset at which the half-space $\hat{\bf b}_n^{\mathsf T}\widetilde{\bx}''\leq\hat h_n$ contains $\mathcal X$, with $\widetilde{\bx}''$ a point in the reduced space.

\paragraph*{Facet adjustment and spatial source estimation}
Set $\bar h_n\triangleq\hat h_n/c$, where $c\geq1$ is a common factor for the facet offsets~\cite{HyperCSI}. For a nondegenerate simplex, $\hat{\boldsymbol\alpha}_n$ estimates $\boldsymbol\alpha_n$ at the unique intersection of the $N-1$ planes $\hat{\bf b}_k^{\mathsf T}\widetilde{\bx}''=\bar h_k$ for $k\ne n$. The affine map in \eqref{eq:DRall} lifts this vertex to the estimated standardized voxel-wise map:
\begin{equation}\label{eq:adcsivertexlift}
\hat{\bs}_n={\bf C}\hat{\boldsymbol\alpha}_n+{\bf d}\in\mathbb R^V.
\end{equation}

\paragraph*{Temporal activity estimation}
The mixing coefficient $a_{nt}$ in \eqref{eq:XisSA} is rescaled by standardization (Lemma~\ref{thm:CGrelation}; Appendix~\ref{app:adcsi}). We denote the estimate of the resulting weight by $\hat a_{nt}$, the contribution of source $n$ to standardized volume $t$. It is the clipped ratio of the signed distances of $\widetilde{\bx}''_t$ and $\hat{\boldsymbol\alpha}_n$ to the same adjusted opposite facet~\cite{HyperCSI}:
\begin{equation}\label{eq:adcsitemporal}
\hat a_{nt}=\left(
\frac{\bar h_n-\hat{\bf b}_n^{\mathsf T}\widetilde{\bx}''_t}
     {\bar h_n-\hat{\bf b}_n^{\mathsf T}\hat{\boldsymbol\alpha}_n}
\right)^{+}.
\end{equation}
Before clipping, the ratio is a barycentric coordinate: one at $\hat{\boldsymbol\alpha}_n$ and zero on facet $n$. Clipping enforces nonnegativity and can change the unit sum.

Stage~2 uses $\hat{\bS}=[\hat{\bs}_1,\ldots,\hat{\bs}_N]\in\mathbb R^{V\times N}$ and $\hat{\bA}=[\hat a_{nt}]\in\mathbb R^{N\times T}$, where row $n$ of $\hat{\bA}$ is the temporal curve $\hat{\ba}_n^{\mathsf T}$ paired with $\hat{\bs}_n$.
}

\begin{figure}[!t]
\centering
\includegraphics[width=1\linewidth]{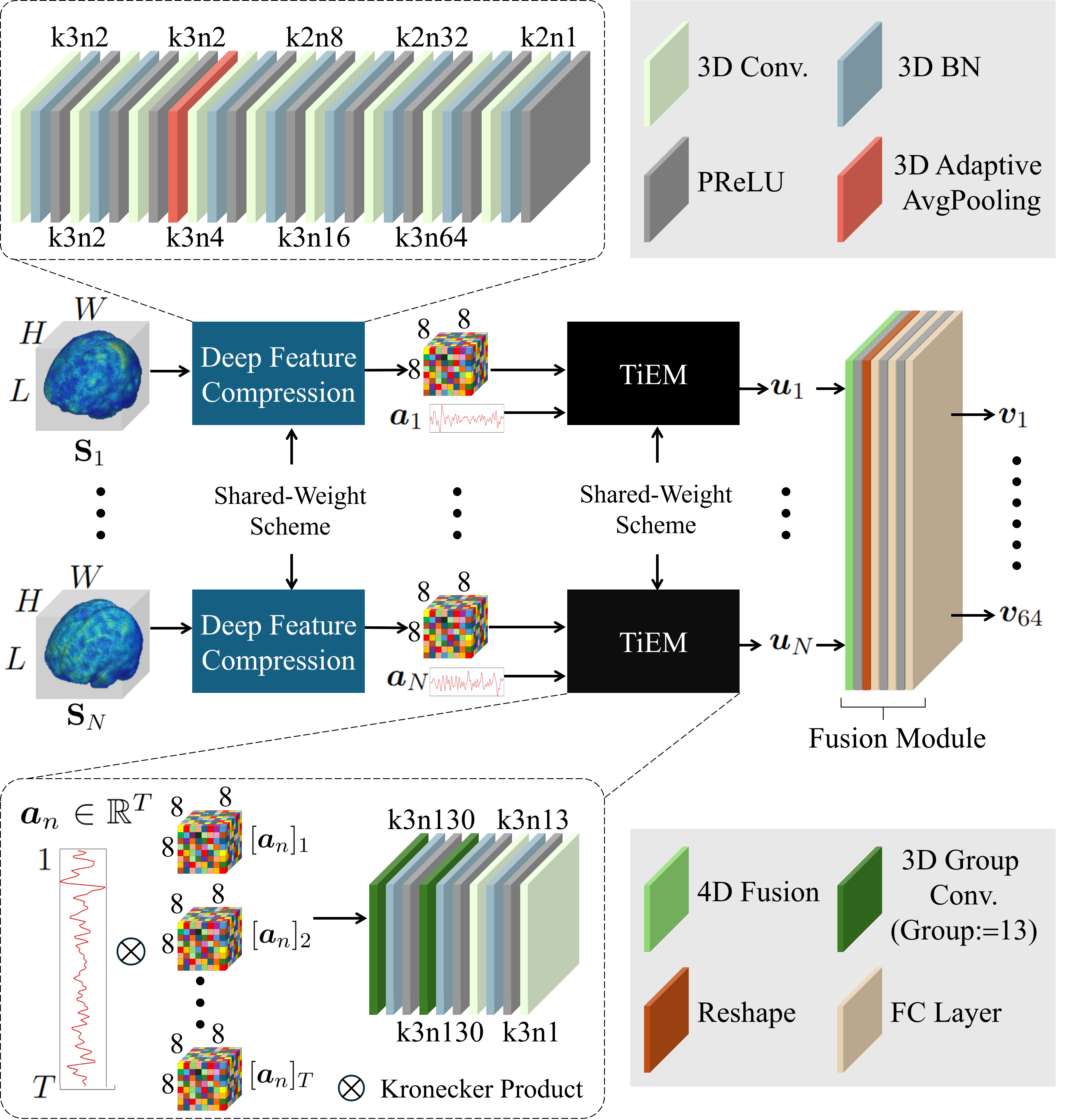}
\caption{Deep spatiotemporal feature analysis (Stage~2). Shared 3D-CNN tracks extract spatial features from the estimated source maps (labeled $\mathbf{S}_n$ in the diagram), and TiEM combines them with the corresponding estimated temporal activity. The fusion module outputs 64 four-dimensional vectors for Stage~3. The notation k($s$)n($c$) denotes a convolution with kernel size $s$ and $c$ output channels.}\label{fig:DEEParchitecture}
\vspace{-0.3cm}
\end{figure}

Let us conclude the Stage 1 of GeoQuanAD by the following remarks.
First, Craig simplex is used for AD brain investigation for the first time.
Given the very large $V$, AD-CSI is still ultrafast for high-accuracy brain source recovery; provably, under rather mild condition, Craig simplex is mathematically guaranteed to be the true source simplex \cite{lin2015identifiability,AAA}.
{\green Second, in AD-CSI, the two-stage dimension reduction in \eqref{eq:DR1}-\eqref{eq:DRall} addresses the huge dimensionality $V$ of the rs-fMRI data.}
Third, AD-CSI supplies estimated voxel-wise source maps $\hat{\bS}$ and their paired temporal activity $\hat{\bA}$. Stage~2 uses each map and its corresponding temporal curve to learn that source's spatiotemporal features [Fig.~\ref{fig:flowAD}(e)].

\vspace{-.1cm}
\subsection{Deep Spatiotemporal Feature Analysis}\label{sec:stage2}

As illustrated in Fig. \ref{fig:flowAD}(e), Stage 2 learns compact spatiotemporal features for the quantum detector (Stage~3) from the $N$ individualized source maps and their paired temporal activity.
The design of Stage 2 is detailed in Fig. \ref{fig:DEEParchitecture}.

\begin{figure}[!t]
    \centering
    \includegraphics[width=1\linewidth]{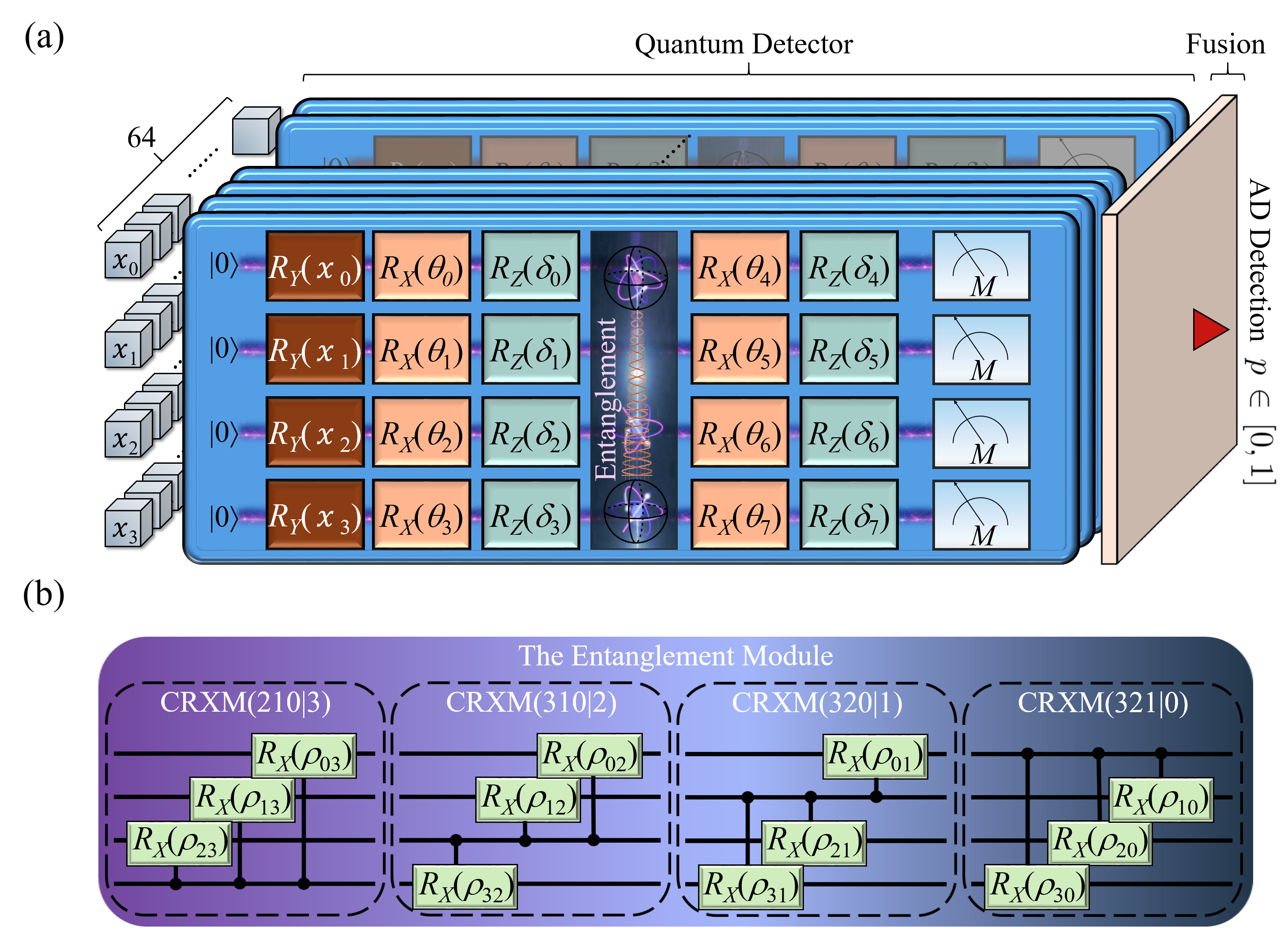}
\caption{Quantum multihead AD detection (Stage~3). (a) Each of the 64 feature vectors is angle-encoded~\cite{weigold2021encoding} and processed by a four-qubit QUEEN head. Fully connected layers fuse the head measurements into the AD score $p$. (b) Circulant controlled rotation X modules (CRXMs) entangle the qubits; $\textrm{CRXM}(abc\!\mid\! d)$ uses qubit $d$ to control qubits $a$, $b$, and $c$.}\label{fig:QNN}
\vspace{-12pt}
\end{figure}

We begin by mentioning the design philosophy.
The deployment is composed of two phases [i.e., deep feature compression (phase 1) and deep feature fusion (phase 2)].
Phase 1 highly compresses the source information into $N$ compact $8\times 8\times 8$ spatial features that are then undergoing the temporal encoding to obtain the spatiotemporal features $\bu_1,\dots,\bu_N$ (Fig. \ref{fig:DEEParchitecture}), while phase 2 ensures that the receptive field of each deep fusion feature $\bv_i$ covers all the $N$ compact source features $\bu_1,\dots,\bu_N$, meaning that the information from the $T$ time instances are all compressed and fused into each $\bv_i$ for the subsequent quantum AD detection.
The above idea is illustrated in detail below.

To facilitate lightweight AI, Stage 2 further compresses the $N$ large source tensors ($H\times W\times L\approx 10^6$) into $N$ compact refined feature tensors, each of size $8\times 8\times 8$ ($\approx 10^{2.7}$), using 3D convolution kernels for capturing deep spatial features of the brain sources.
The compression is critical as near-term quantum computers often have very limited number of quantum bits (qubits), such as the 127-qubit IBM Eagle and 433-qubit Osprey; this explains why those most advanced QUEENs are often accompanied with traditional deep compression modules \cite{ball2021first,castelvecchi2023ibm,HyperKING}.

The proposed deep network in GeoQuanAD is summarized in Fig. \ref{fig:DEEParchitecture}.
Geometrically, as the $N$ sources returned by AD-CSI represent the $N$ simplex vertices  (Lemma \ref{thm:CGrelation}), their roles are symmetric in this sense.
Thus, the $N$ deep tracks (each processing one image source) are designed in a symmetric shared-weight scheme (Fig. \ref{fig:DEEParchitecture}), and this also echoes our lightweight design.
Moreover, although the AD detection intuitively relates only to the sources (brain functional networks) and has nothing to do with $\bA$, we surprisingly found that the temporal information retained in $\bA$ greatly improves the detection accuracy, as will be experimentally demonstrated {\blue [Table~\ref{tab:geoquanad_comprehensive_ablation}]}.
The shared 3D-CNN produces a spatial tensor $\mathbf F_n\in\mathbb R^{8\times8\times8}$ from source map $\hat{\bs}_n$. The Kronecker product $\hat{\ba}_n\otimes\mathbf F_n$ scales this tensor at time $t$ by the paired coefficient $\hat a_{nt}$. TiEM compresses these time-indexed tensors into the local spatiotemporal feature $\bu_n\in\mathbb R^{8\times8\times8}$ (Fig.~\ref{fig:DEEParchitecture}).

Global fusion maps $\bu_1,\dots,\bu_N$ to 64 vectors $\bv_i\in\mathbb R^4$, where $i=1,\ldots,64$ indexes the quantum heads. Each vector supplies four encoding angles to one four-qubit head.
The fusion scheme ensures that each global feature $\bv_i$ has full receptive fields to see all the $N$ sources (Fig. \ref{fig:DEEParchitecture}).
However, as each local feature $\bu_n$ is already temporally encoded by $\hat{\bA}$, this is equivalent to say that each global feature $\bv_i$ actually has full receptive fields to see all the $T$ rs-fMRI images (cf. \eqref{eq:XisSA}).
The head-wise representation thus draws on all $T$ time points while requiring four qubits per circuit.

\begin{table}[!t]
\caption{Quantum operations in GeoQuanAD. These matrices describe rotations and the Pauli-X observable~\cite{crooks2020gates,nielsen2010quantum}.
The angle $\theta$ is in radians, and $i$ is the imaginary unit ($i^2=-1$). In CRX, control states $|0\rangle$ and $|1\rangle$ select the identity and $R_X(\theta)$ blocks acting on the target, respectively. The symbol $M$ denotes measurement of Pauli-X.
$\bI_2$ and $\bm 0$ are the $2\times 2$ identity matrix and zero matrix, respectively.
}\label{tab:common_qu_gate}
\begin{center}
\begin{tabular}{|c c c|} 
 \hline
 \rule{0pt}{2ex}
 Operation & Symbol & Matrix 
 \rule{0pt}{2ex}
 \\
 \hline
 \rule{0pt}{4ex}
 Rotation X
 &
 \begin{tikzcd}
    \qw & \gate{R_{X}(\theta)} & \qw
 \end{tikzcd}
 &
 $\begin{pmatrix}
    \cos(\theta/2) & -i \sin(\theta/2) \\
    -i \sin(\theta/2) & \cos(\theta/2)
\end{pmatrix}$
 \rule{0pt}{4ex}
 \\ 
 \hline
 \rule{0pt}{4ex}
 Rotation Y
 &
 \begin{tikzcd}
    \qw & \gate{R_{Y}(\theta)} & \qw 
 \end{tikzcd}
 & 
 $\begin{pmatrix}
   \cos(\theta/2) & - \sin(\theta/2) \\
    \sin(\theta/2) & \cos(\theta/2)
\end{pmatrix}$
 \rule{0pt}{4ex}
\\
\hline
 \rule{0pt}{4ex}
 Rotation Z
 &
 \begin{tikzcd}
    \qw & \gate{R_{Z}(\theta)} & \qw 
 \end{tikzcd}
 & 
 $\begin{pmatrix}
    e^{-i (\theta/2)} & 0 \\
    0 & e^{i(\theta/2)}
\end{pmatrix}$
 \rule{0pt}{4ex}
  \\
 \hline
 
\rule{0pt}{4ex}
 Pauli-X
 &
 \begin{tikzcd}
    \qw & \gate{M} & \qw
 \end{tikzcd}
 &
 $\begin{pmatrix}
    0 & 1 \\
    1 & 0
\end{pmatrix}$
\\
\hline

 \rule{0pt}{7ex}
 CRX
 &
 \begin{tikzcd}
    \qw & \ctrl{1} & \qw \\
    \qw & \gate{R_{X}} & \qw
 \end{tikzcd}
 &
 $\begin{pmatrix}
    \bI_2 & {\bm 0} \\
    {\bm 0} & R_X(\theta) 
\end{pmatrix}$
 \rule{0pt}{4ex}
 \\
 \hline
\end{tabular}
\end{center}
\end{table}

\begin{table*}[!t]
\centering
\caption{{\green Within-scanner small-data comparison of GeoQuanAD with representative AD detection models. Boldface indicates the highest reported mean within each cohort.}}
\label{tab:geoquanad_peer_comparison}

\small
\setlength{\tabcolsep}{5pt}
\renewcommand{\arraystretch}{1.08}

\begin{tabular}{ccccccc}
\toprule
Dataset & Metrics
& MCADNNet
& gICA 3D-VGG
& BCGCN
& STGTN
& GeoQuanAD \\
\midrule

\multirow{5}{*}{Philips}
& DA (\%)
& $74.29 \pm 6.02$
& $74.29 \pm 6.02$
& $74.29 \pm 3.69$
& $75.71 \pm 4.99$
& $\mathbf{95.00} \pm 4.82$ \\

& $\kappa$ ($\times 100$)
& $48.57 \pm 12.05$
& $48.21 \pm 10.63$
& $48.57 \pm 7.38$
& $51.43 \pm 10.00$
& $\mathbf{90.00} \pm 9.64$ \\

& PRE (\%)
& $78.33 \pm 13.25$
& $79.26 \pm 14.76$
& $75.65 \pm 10.82$
& $75.50 \pm 7.20$
& $\mathbf{96.07} \pm 6.34$ \\

& RE (\%)
& $74.29 \pm 21.08$
& $73.21 \pm 19.37$
& $77.14 \pm 15.36$
& $78.57 \pm 13.86$
& $\mathbf{94.29} \pm 7.38$ \\

& F1 (\%)
& $73.05 \pm 9.34$
& $73.04 \pm 7.60$
& $74.45 \pm 5.89$
& $76.10 \pm 5.80$
& $\mathbf{94.93} \pm 4.87$ \\

\midrule

\multirow{5}{*}{Siemens}
& DA (\%)
& $75.83 \pm 2.64$
& $78.33 \pm 5.83$
& $77.50 \pm 4.03$
& $80.00 \pm 4.30$
& $\mathbf{85.00} \pm 3.51$ \\

& $\kappa$ ($\times 100$)
& $41.23 \pm 11.01$
& $45.68 \pm 16.73$
& $42.30 \pm 13.86$
& $51.80 \pm 12.92$
& $\mathbf{65.16} \pm 8.74$ \\

& PRE (\%)
& $78.55 \pm 19.10$
& $86.17 \pm 18.33$
& $\mathbf{87.67} \pm 16.47$
& $80.83 \pm 16.69$
& $83.00 \pm 11.83$ \\

& RE (\%)
& $52.50 \pm 27.51$
& $50.00 \pm 23.57$
& $45.00 \pm 22.97$
& $60.00 \pm 24.15$
& $\mathbf{72.50} \pm 14.19$ \\

& F1 (\%)
& $55.53 \pm 14.50$
& $57.79 \pm 16.93$
& $54.05 \pm 15.61$
& $64.64 \pm 12.33$
& $\mathbf{75.79} \pm 6.99$ \\

\bottomrule
\end{tabular}
\end{table*}

\subsection{Quantum Multihead AD Detection}\label{sec:stage3}

Prior quantum learning applications include change detection, mangrove mapping, drought forecasting, and Earth observation classification~\cite{QUEENG,QEDNET,SquareMamba,quantumieee}. We implement EEGU with multihead QUEEN~\cite{IWD-QUEEN}, coupling Stage~2's full-scan features within each head via controlled rotation X (CRX) and fusing the measurements [Fig.~\ref{fig:QNN}(a)].

Stage~3 angle-encodes the four components of each $\bv_i$ with one $R_Y(\theta)$ gate per qubit~\cite{weigold2021encoding,nielsen2010quantum}. Each component supplies the angle $\theta$ of its input gate; the subsequent $R_X$ and $R_Z$ angles are trainable [Fig.~\ref{fig:QNN}(a)].
All the quantum neurons used in GeoQuanAD are collectively defined in Table \ref{tab:common_qu_gate}, and required backgrounds about quantum computing and quantum deep learning can be found in \cite[Section 2]{HyperQUEEN}.
As each $\bv_i$ has full receptive fields (Fig. \ref{fig:DEEParchitecture}), it is processed by an independent quantum head, thus leading to the 64-head QUEEN architecture [Fig. \ref{fig:QNN}(a)].
%

The deployment of quantum neurons in GeoQuanAD is displayed in Fig. \ref{fig:QNN}(a), where the qubits are strongly entangled using the controlled rotation X module (CRXM).
The 4 CRXMs, deployed under the regular circulant scheme [Fig. \ref{fig:QNN}(b)], allow the 4 qubits of $\bv_i$ to control each other.
In $\textrm{CRXM}(abc\!\mid\! d)$, $a,b,c,d$ are distinct wire indices within a head: wire $d$ controls the three CRX gates with targets $a$, $b$, and $c$.
{\blue Section~\ref{sec:Ablation} (Table~\ref{tab:geoquanad_quantum_ablation}) compares the full circuit with variants that omit either the trainable single-qubit rotations or the CRX entanglement module.}
Each head returns four Pauli-X expectation values, one per output qubit, representing the mean outcome of its Pauli-X measurement. Fully connected layers fuse these 256 real measurements to obtain the scalar AD logit $\ell$, which a sigmoid converts to the detection score $p=1/(1+e^{-\ell})$ [Fig.~\ref{fig:QNN}(a)].

For subject $i$, let $p_i$ be the sigmoid AD score and $y_i\in\{0,1\}$ the reference label, where $1$ denotes AD and $0$ denotes NC. The per-subject weighted binary cross-entropy (BCE) loss is
\begin{equation}\label{BCE_loss}
\mathcal{L}_\text{BCE} = -\left[ p_{\text{weight}}\, y_i \log(p_i) + (1 - y_i) \log(1 - p_i) \right],
\end{equation}
where $p_{\text{weight}}=2$ weights the AD term. The equivalent logit-based implementation takes the pre-sigmoid output as input.
The network parameters of quantum neurons [Fig. \ref{fig:QNN}(a)] are trained/optimized to learn the AD-related features using Adam optimizer \cite{kingma2014adam}.

GeoQuanAD is very lightweight, containing only about 0.2M network parameters.
The computational time of GeoQuanAD [including convex AD-CSI (Stage 1), deep spatiotemporal analysis (Stage 2), and quantum detection (Stage 3)] takes only about 0.2 seconds for rs-fMRI data with $T= 130$ scanning time points  [Fig. \ref{fig:flowAD}(e)]. {\blue Model training was performed on an RTX~3090 GPU.}
Such a fast computing should be attributed to the elegant adoption of convex geometry theory and the lightweight design of deep architectures, again echoing the recent convex/deep (CODE) small-data learning mechanism \cite{CODE,NCCODE}.
As a side remark, Stage 2 adopts the shared-weight scheme (SWS) based on the order-invariance property of vertices to achieve lightweight AI (Fig. \ref{fig:DEEParchitecture}), while Stage 3 adopts non-SWS design to achieve independent multihead quantum information processing.

\section{Experimental Results and Discussion}\label{sec: Experiment}

\subsection{\green Data and Experimental Setup}\label{expADNI}

{\green
{\blue We downloaded 3.0-T functional and anatomical MRI data from the Alzheimer's Disease Neuroimaging Initiative (ADNI; \href{https://adni.loni.usc.edu}{adni.loni.usc.edu}) on February 14, 2025. ADNI tracks progression from mild cognitive impairment to AD using longitudinal imaging, biomarkers, and clinical assessments. Philips includes 28 AD and 29 NC participants; Siemens includes 23 AD and 32 NC. We retain the first $T=130$ volumes after discarding the initial 10 of 140 Philips and 197 Siemens volumes. Preprocessing uses realignment with susceptibility-distortion-interaction correction, slice-timing correction, segmentation, Montreal Neurological Institute (MNI) normalization, and smoothing, without outlier detection (including ART). The resulting volumes are $91\times109\times91$ voxels (Appendix~\ref{app:implementation}).}

{\blue For each seed and cohort, we train a separate model on a subject-disjoint train/validation/test split of 35/8/14 (Philips) or 35/8/12 (Siemens). Both classes appear in every split, with balance prioritized in that order. We estimate $N=10$ AD-CSI sources and temporal coefficients per subject. PyTorch/PennyLane \cite{pytorch,pennylane} training uses Adam \cite{kingma2014adam}, batches of 4, and cosine annealing from $3\times10^{-4}$ toward $2.5\times10^{-4}$. Both branches use GroupNorm without dropout. Weighted BCE uses logits and positive-class weight 2.0; sigmoid outputs above 0.5 indicate AD. We train for up to 50 epochs (validation-loss patience 25) and test the checkpoint with minimum validation loss.}

}

{\blue Treating AD as positive and NC as negative, we compute subject-level DA, Cohen's $\kappa$, precision (PRE), recall (RE), and F1 for each run and summarize them by their mean and standard deviation across runs. For a given run, the test-set size is $n=\mathrm{TP}+\mathrm{TN}+\mathrm{FP}+\mathrm{FN}$, DA$=(\mathrm{TP}+\mathrm{TN})/n$, PRE$=\mathrm{TP}/(\mathrm{TP}+\mathrm{FP})$, RE$=\mathrm{TP}/(\mathrm{TP}+\mathrm{FN})$, and F1$=2\mathrm{TP}/(2\mathrm{TP}+\mathrm{FP}+\mathrm{FN})$. Here TP, TN, FP, and FN are true-positive, true-negative, false-positive, and false-negative counts, respectively identifying detected AD, correctly classified NC, NC classified as AD, and AD classified as NC. Chance-corrected agreement is $\kappa=(\mathrm{DA}-p_e)/(1-p_e)$, where $p_e=[(\mathrm{TP}+\mathrm{FP})(\mathrm{TP}+\mathrm{FN})+(\mathrm{TN}+\mathrm{FN})(\mathrm{TN}+\mathrm{FP})]/n^2$ is expected agreement computed from the reference and predicted class proportions~\cite{brennan1981coefficient}. All table metrics are scaled by 100; standard deviations describe between-run variation. GeoQuanAD and its component variants use 10 runs with different random seeds per cohort.}

\begin{figure*}[!t]
\centering
\subfigure{\includegraphics[width=0.74\textwidth]{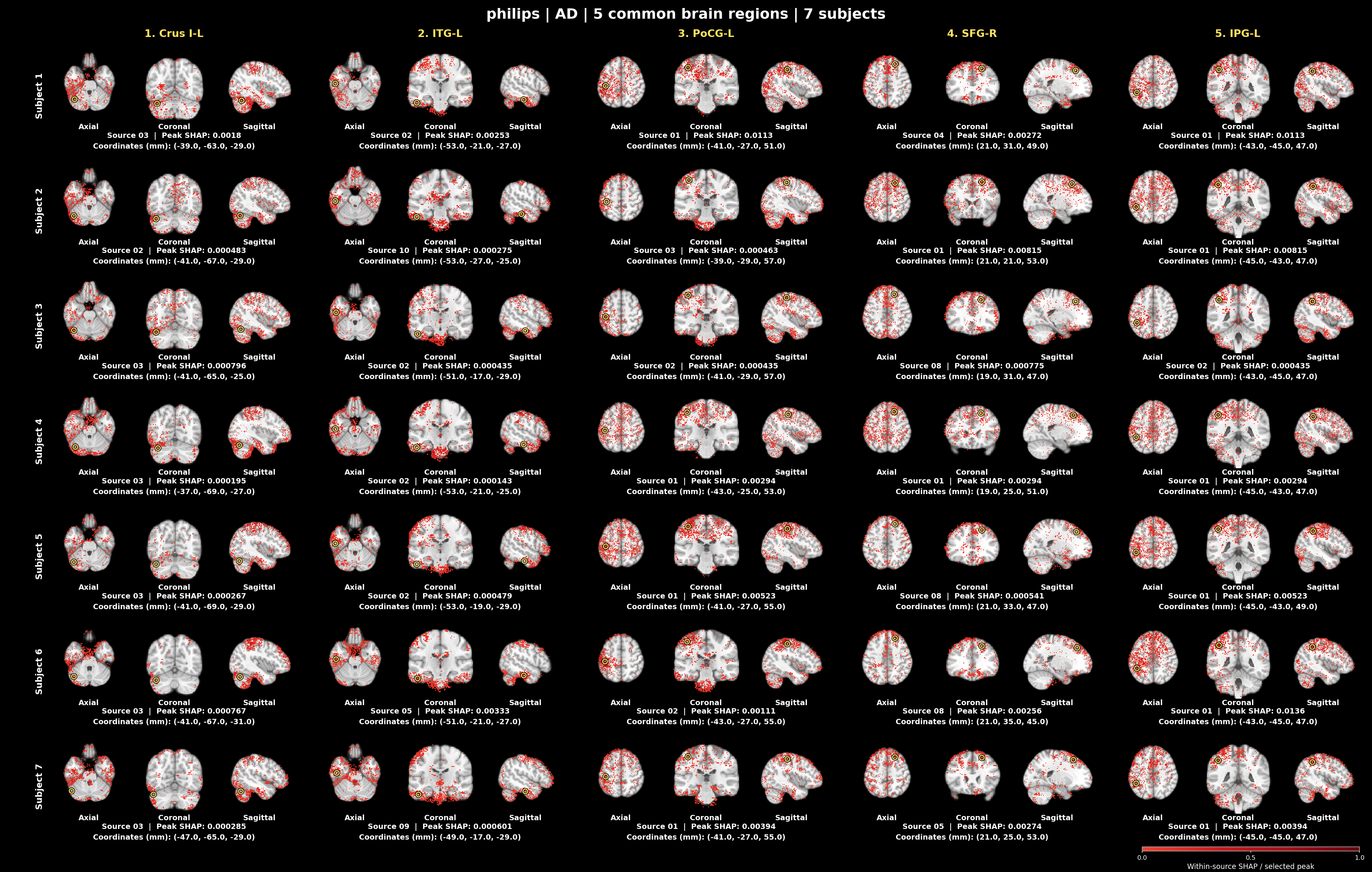}}
\par\smallskip
\subfigure{\includegraphics[width=0.74\textwidth]{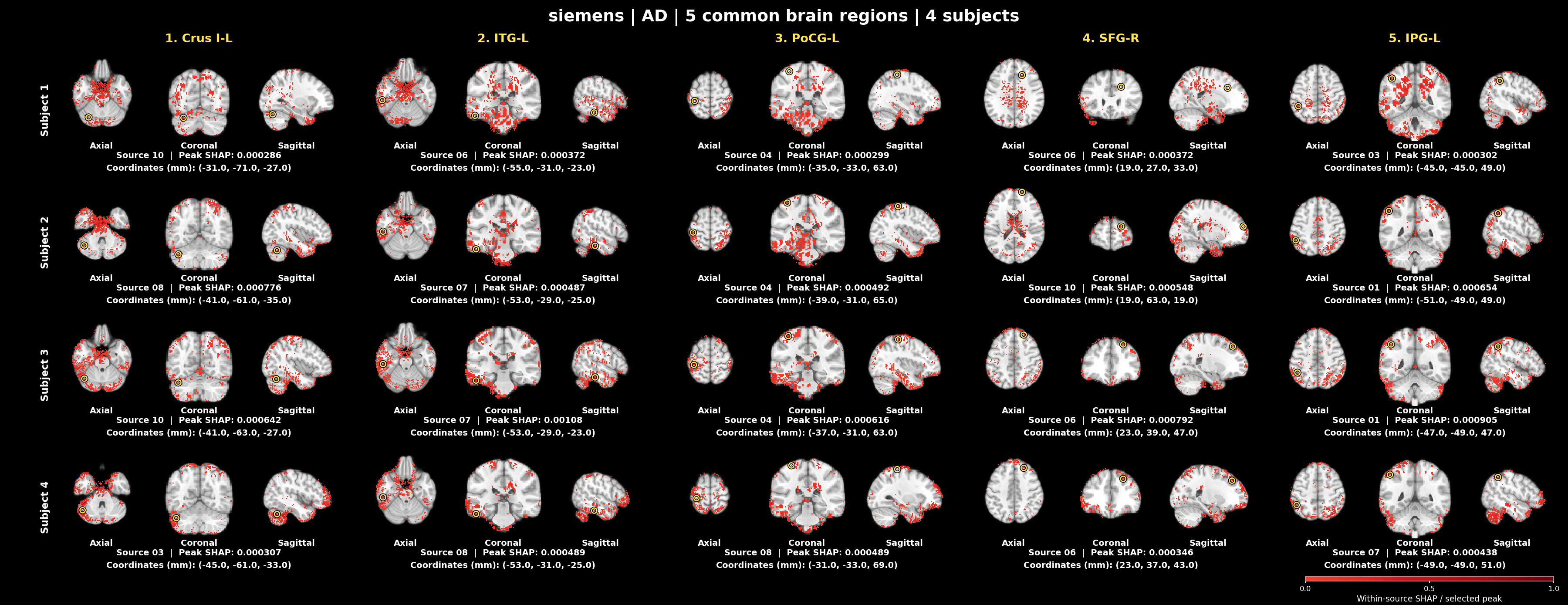}}
\caption{{\blue SHAP attribution maps for participants with AD (Philips above Siemens). Rows denote participants and columns denote AAL regions. Colors show absolute SHAP values normalized by the maximum among retained voxels in each source map. Yellow circles mark the retained voxel closest to the centroid of the retained voxels in each region.}}\label{fig:shap_examples}
\end{figure*}

\vspace{-4pt}
\subsection{\blue Comparison with AD Detection Methods}\label{smallexp}
\vspace{-3pt}

{\blue Table~\ref{tab:geoquanad_peer_comparison} compares GeoQuanAD with four baselines that use slice-based CNNs, volumetric CNNs, graph convolution, or spatial and temporal Transformers (Fig.~\ref{fig:flowAD}(a)-(d); Appendix~\ref{app:implementation}). Because the Philips and Siemens cohorts differ in acquisition protocol and observed BOLD intensity distributions, we report results separately under the same within-scanner evaluation protocol.

With limited available data, GeoQuanAD led in mean DA and F1 in both cohorts. Its mean DA exceeded that of STGTN, the strongest baseline, by 19.29 percentage points on Philips and 5.00 on Siemens. On Siemens, BCGCN led in precision, while GeoQuanAD achieved higher recall (72.50\% versus 45.00\%). The gains are measured for the complete pipeline; Section~\ref{sec:Ablation} examines the contributions of the source representation, temporal encoding, and quantum detector separately.}

\vspace{-0.3cm}
\subsection{\blue Component and Representation Comparisons}\label{sec:Ablation}
{\green
{\blue Table~\ref{tab:geoquanad_comprehensive_ablation} compares temporal encoding and source representations. Removing TiEM lowers mean DA on both cohorts, supporting the use of temporal activity alongside spatial maps. Replacing individualized AD-CSI with gICA while retaining TiEM (gICA w/ TiEM; Appendix~\ref{app:implementation}) also lowers mean DA. Adding TiEM to gICA raised mean DA from 47.14\% to 67.86\% on Philips and from 58.33\% to 67.50\% on Siemens.}

\begin{table}[!t]
\centering
{\color{black}
\caption{{\blue Ablation of TiEM and comparison of AD-CSI and gICA. All variants retain the quantum detector. Boldface indicates the highest reported mean for each metric within each cohort.}}
\label{tab:geoquanad_comprehensive_ablation}
\footnotesize
\setlength{\tabcolsep}{3pt}
\renewcommand{\arraystretch}{0.99}
\begin{tabular}{@{}l@{\hspace{1.5pt}}cccc@{}}
\toprule
Philips & GeoQuanAD & w/o TiEM & gICA w/ TiEM & gICA w/o TiEM \\
\midrule
DA & $\mathbf{95.00} \pm 4.82$ & $51.43 \pm 4.52$ & $67.86 \pm 6.07$ & $47.14 \pm 6.90$ \\
$\kappa$ & $\mathbf{90.00} \pm 9.64$ & $2.86 \pm 9.04$ & $35.71 \pm 12.14$ & $-5.71 \pm 13.80$ \\
PRE & $\mathbf{96.07} \pm 6.34$ & $51.00 \pm 3.16$ & $65.58 \pm 9.71$ & $47.30 \pm 6.81$ \\
RE & $\mathbf{94.29} \pm 7.38$ & $92.86 \pm 13.88$ & $82.86 \pm 13.13$ & $88.57 \pm 25.02$ \\
F1 & $\mathbf{94.93} \pm 4.87$ & $65.37 \pm 4.58$ & $72.05 \pm 4.13$ & $61.19 \pm 12.60$ \\
\midrule
Siemens & GeoQuanAD & w/o TiEM & gICA w/ TiEM & gICA w/o TiEM \\
\midrule
DA & $\mathbf{85.00} \pm 3.51$ & $61.67 \pm 20.11$ & $67.50 \pm 2.64$ & $58.33 \pm 14.16$ \\
$\kappa$ & $\mathbf{65.16} \pm 8.74$ & $20.95 \pm 32.11$ & $8.00 \pm 16.87$ & $1.33 \pm 12.88$ \\
PRE & $\mathbf{83.00} \pm 11.83$ & $41.19 \pm 30.86$ & $11.67 \pm 24.91$ & $14.17 \pm 19.27$ \\
RE & $\mathbf{72.50} \pm 14.19$ & $57.50 \pm 39.18$ & $15.00 \pm 33.75$ & $27.50 \pm 38.10$ \\
F1 & $\mathbf{75.79} \pm 6.99$ & $44.78 \pm 29.25$ & $12.38 \pm 26.20$ & $18.33 \pm 24.61$ \\
\bottomrule
\end{tabular}
}
\vspace{-.3cm}
\end{table}

\begin{table}[!t]
\centering
{\color{black}
\caption{{\blue Quantum detector ablation. The full circuit combines trainable single-qubit rotations and CRX entanglement. The classical MLP head variant uses an MLP in each head and the same final fully connected layers. The w/o Entanglement and w/o Trainable Rotations variants omit the CRX entanglement module and the trainable single-qubit rotations, respectively. Boldface indicates the highest reported mean for each metric within each cohort.}}
\label{tab:geoquanad_quantum_ablation}
\footnotesize
\setlength{\tabcolsep}{3pt}
\renewcommand{\arraystretch}{0.99}
\begin{tabular}{@{}l@{\hspace{1.5pt}}cccc@{}}
\toprule
Philips & GeoQuanAD & \makecell{w/o\\Entanglement} & \makecell{w/o Trainable\\Rotations} & \makecell{Classical\\MLP head} \\
\midrule
DA & $\mathbf{95.00} \pm 4.82$ & $70.00 \pm 18.69$ & $72.86 \pm 23.04$ & $67.14 \pm 19.69$ \\
$\kappa$ & $\mathbf{90.00} \pm 9.64$ & $40.00 \pm 37.40$ & $45.71 \pm 46.10$ & $34.29 \pm 39.38$ \\
PRE & $\mathbf{96.07} \pm 6.34$ & $67.63 \pm 17.56$ & $71.63 \pm 22.22$ & $66.55 \pm 20.06$ \\
RE & $94.29 \pm 7.38$ & $90.00 \pm 11.76$ & $\mathbf{95.71} \pm 9.64$ & $92.86 \pm 7.53$ \\
F1 & $\mathbf{94.93} \pm 4.87$ & $76.17 \pm 13.46$ & $80.15 \pm 15.65$ & $75.70 \pm 12.51$ \\
\midrule
Siemens & GeoQuanAD & \makecell{w/o\\Entanglement} & \makecell{w/o Trainable\\Rotations} & \makecell{Classical\\MLP head} \\
\midrule
DA & $\mathbf{85.00} \pm 3.51$ & $65.83 \pm 17.76$ & $61.67 \pm 18.51$ & $69.17 \pm 15.74$ \\
$\kappa$ & $\mathbf{65.16} \pm 8.74$ & $27.84 \pm 29.69$ & $9.21 \pm 34.40$ & $30.19 \pm 27.88$ \\
PRE & $\mathbf{83.00} \pm 11.83$ & $50.36 \pm 27.57$ & $28.31 \pm 31.80$ & $49.95 \pm 32.29$ \\
RE & $\mathbf{72.50} \pm 14.19$ & $57.50 \pm 28.99$ & $32.50 \pm 35.45$ & $52.50 \pm 36.23$ \\
F1 & $\mathbf{75.79} \pm 6.99$ & $50.87 \pm 24.30$ & $28.71 \pm 31.81$ & $47.44 \pm 28.68$ \\
\bottomrule
\end{tabular}
}
\vspace{-.3cm}
\end{table}

{\blue Table~\ref{tab:geoquanad_quantum_ablation} compares detector configurations. In the classical MLP head variant, separate MLPs process the features in each head, and the final fully connected layers fuse the head outputs (Appendix~\ref{app:implementation}). For the variant without entanglement, mean DA decreased from 95.00\% to 70.00\% on Philips and from 85.00\% to 65.83\% on Siemens (echoing the EEGU comparison in Fig.~\ref{fig:flowAD}(f)). Removing the trainable single-qubit rotations also lowered mean DA in both cohorts. The full circuit also had higher mean F1 and lower between-run variability in DA and F1. The w/o Trainable Rotations variant gives slightly higher Philips recall, with lower precision and F1.}

{\blue Table~\ref{tab:geoquanad_source_ablation} reports the sensitivity of detection performance to the number of AD-CSI sources. Among $N=5$, $10$, and $15$, $N=10$ achieves the highest mean DA, $\kappa$, precision, and F1 in both cohorts and ties for highest recall. These results support the choice of $N=10$ as the AD-CSI model order among the settings evaluated.}
}

\vspace{-0.1cm}

\begin{figure*}[!t]
\centering
\subfigure{\includegraphics[height=0.324\textwidth]{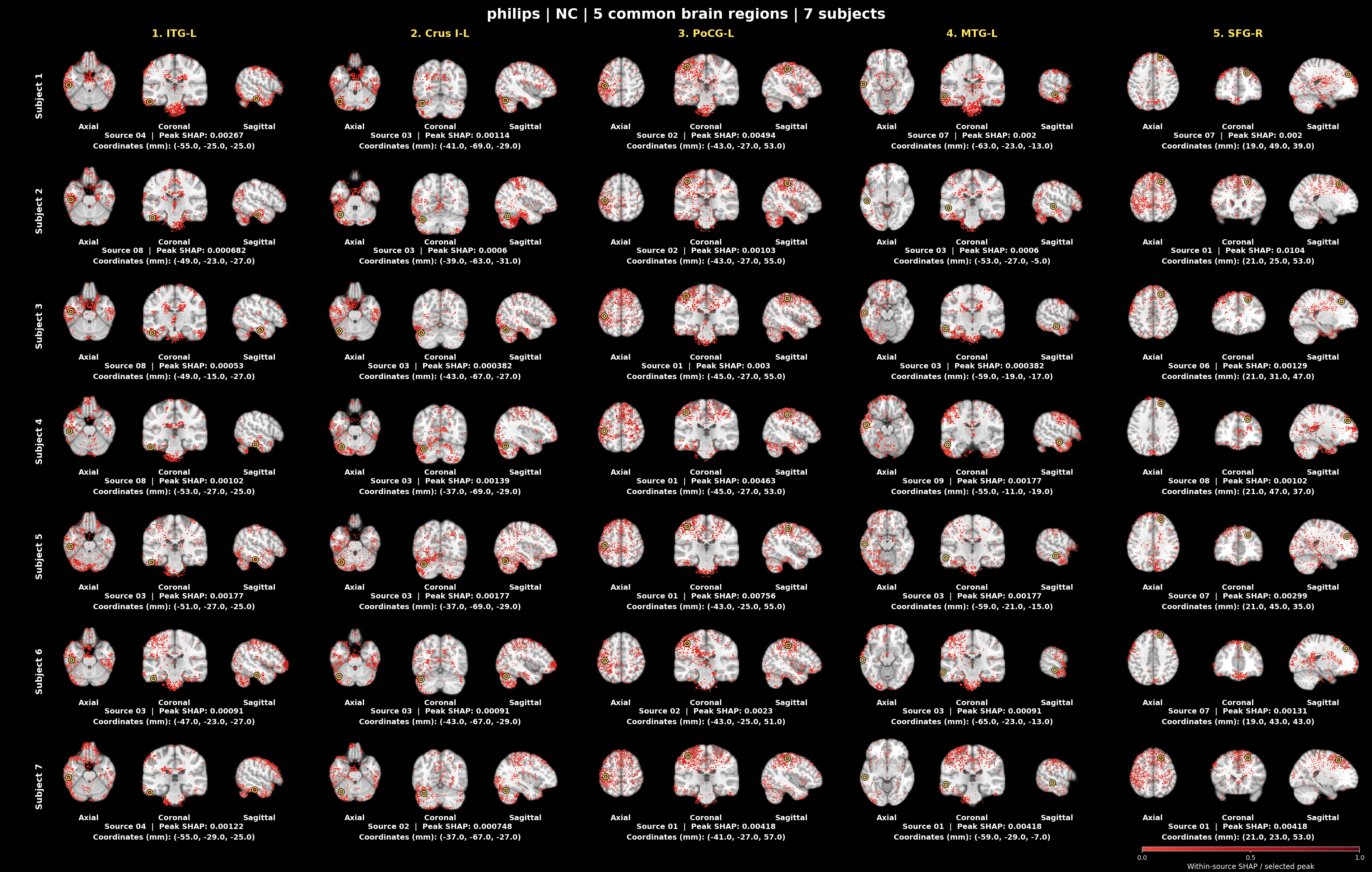}}
\hfill
\subfigure{\includegraphics[height=0.324\textwidth]{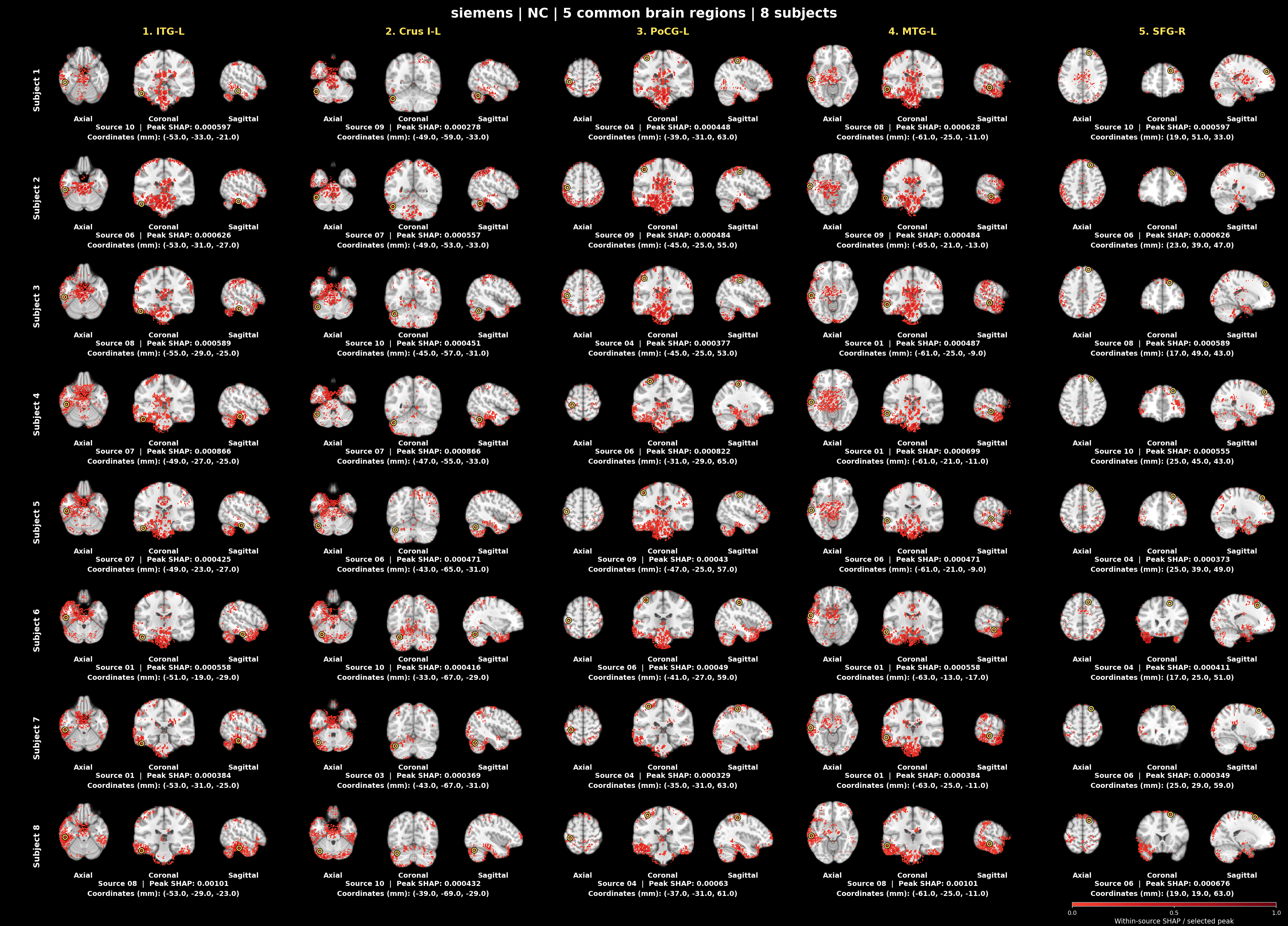}}
\caption{{\blue SHAP attribution maps for cognitively normal participants (Philips on the left, Siemens on the right). Rows denote participants and columns denote AAL regions. Colors show absolute SHAP values normalized by the maximum among retained voxels in each source map. Yellow circles mark the retained voxel closest to the centroid of the retained voxels in each region.}}\label{fig:shap_philips_nc}
\end{figure*}

\subsection{\blue SHAP Attribution Analysis}
\label{shapinterpre}

{\blue
We use SHAP~\cite{SHAP} to trace contributions to the AD score back to brain regions, because AD-CSI estimates sources individually and source indices may differ across subjects. For each cohort, we explain the pre-sigmoid AD logit $\ell$ of the run with the highest test DA among ten runs, attributing it jointly to spatial and temporal inputs (Appendix~\ref{app:implementation}). Fig.~\ref{fig:shap_examples} shows the AD maps for Philips (top) and Siemens (bottom). Fig.~\ref{fig:shap_philips_nc} shows the NC maps for Philips (left) and Siemens (right). Within each diagnosis, the maps display AAL regions shared by all included subjects in both cohorts. Colors show absolute attributions normalized within each source.

\begin{table}[!t]
\centering
{\color{black}
\caption{{\blue Sensitivity to the number of AD-CSI sources. GeoQuanAD uses $N=10$. Boldface indicates the highest reported mean for each metric within each cohort.}}
\label{tab:geoquanad_source_ablation}
\footnotesize
\setlength{\tabcolsep}{3pt}
\renewcommand{\arraystretch}{0.99}
\begin{tabular}{@{}lccc@{}}
\toprule
Philips & $N=10$ & $N=5$ & $N=15$ \\
\midrule
DA & $\mathbf{95.00} \pm 4.82$ & $78.57 \pm 11.17$ & $60.71 \pm 14.77$ \\
$\kappa$ & $\mathbf{90.00} \pm 9.64$ & $57.14 \pm 22.34$ & $21.43 \pm 29.55$ \\
PRE & $\mathbf{96.07} \pm 6.34$ & $78.22 \pm 14.68$ & $59.72 \pm 16.21$ \\
RE & $\mathbf{94.29} \pm 7.38$ & $85.71 \pm 11.66$ & $\mathbf{94.29} \pm 7.38$ \\
F1 & $\mathbf{94.93} \pm 4.87$ & $80.54 \pm 8.50$ & $71.64 \pm 8.67$ \\
\midrule
Siemens & $N=10$ & $N=5$ & $N=15$ \\
\midrule
DA & $\mathbf{85.00} \pm 3.51$ & $50.00 \pm 16.67$ & $53.33 \pm 16.29$ \\
$\kappa$ & $\mathbf{65.16} \pm 8.74$ & $9.69 \pm 26.18$ & $1.74 \pm 31.32$ \\
PRE & $\mathbf{83.00} \pm 11.83$ & $37.92 \pm 16.03$ & $28.31 \pm 24.46$ \\
RE & $\mathbf{72.50} \pm 14.19$ & $\mathbf{72.50} \pm 32.17$ & $45.00 \pm 36.89$ \\
F1 & $\mathbf{75.79} \pm 6.99$ & $47.90 \pm 17.94$ & $33.81 \pm 27.25$ \\
\bottomrule
\end{tabular}
}
\vspace{-.3cm}
\end{table}

The Philips maps show four shared regions across AD and NC: left inferior temporal gyrus, left cerebellar Crus~I, left postcentral gyrus, and right superior frontal gyrus. The fifth is the left inferior parietal lobule in AD and the left middle temporal gyrus in NC. These results are consistent with prior studies reporting altered postcentral connectivity in AD~\cite{KIM201318}, and FDG-PET hypometabolism in the left inferior and middle temporal gyri and inferior parietal lobule~\cite{frisch2013memory}. Critically, the separately trained Philips and Siemens detectors yield the same regional labels within each diagnosis, even when source indices differ across subjects. In both cohorts, GeoQuanAD led the baseline methods in mean DA (Table~\ref{tab:geoquanad_peer_comparison}), and AD-CSI outperformed gICA with TiEM and the quantum detector fixed (Table~\ref{tab:geoquanad_comprehensive_ablation}). Together, these results suggest that individualized geometric sources support learning discriminative features traceable to anatomical regions with limited data.
}

\vspace{-.2cm}
\section{Conclusion and Future Work}\label{Conclusion}
{\blue
GeoQuanAD complements local CNN feature extraction with EEGU to model interactions among features from the full rs-fMRI scan. To preserve subject-specific functional information when few scans are available, AD-CSI estimates voxel-wise source maps and paired temporal activity directly from each scan. Two-stage dimensionality reduction makes this decomposition feasible by avoiding large covariance matrix factorization, a bottleneck in high-dimensional medical imaging. The resulting source representations provide the basis for compact full-scan features that fit the available qubit budget. GeoQuanAD outperformed both circuit ablations in mean accuracy across both cohorts, supporting the use of CRX entanglement and trainable rotations (Table~\ref{tab:geoquanad_quantum_ablation}). With TiEM and the quantum detector retained, replacing gICA with AD-CSI increased mean detection accuracy by 27.14 percentage points on Philips and 17.50 on Siemens at the evaluated training sample sizes (Table~\ref{tab:geoquanad_comprehensive_ablation}).

In separate within-scanner evaluations on ADNI data, GeoQuanAD achieved a mean DA of 95\% for Philips and 85\% for Siemens. Exploratory SHAP linked voxel-wise contributions to the AD score from individualized source maps to anatomical brain regions.
Future work will test stimulus decoding from AD-CSI sources in task fMRI~\cite{ma2025brainclip} and GeoQuanAD's robustness to acquisition differences at held-out centers~\cite{payette2025feta}.
}

\raggedbottom
\renewcommand{\thesubsection}{\Alph{subsection}}
\appendices
\vspace{-.3cm}
\section{AD-CSI Proof and Facet Estimation}\label{app:adcsi}
{\emph{Proof.} Let $q_n=\bm 1_V^{\mathsf T}\bs_n$ and $d_t=\bm 1_V^{\mathsf T}\bx_t$ be the sums over the $V$ voxels of source map $n$ and volume $t$, respectively. When $q_n$ and $d_t$ are nonzero, $\bX=\bS\bA$ gives $\widetilde{\bx}_t=\sum_{n=1}^N(q_na_{nt}/d_t)\widetilde{\bs}_n$, where $a_{nt}$ is the entry of $\bA$ for source $n$ and volume $t$. The weight $q_na_{nt}/d_t$ is the modeled share of the volume's voxel sum due to source $n$. The assumed nonnegative weights sum to one by $\sum_{n=1}^N q_na_{nt}=d_t$. Thus each standardized volume lies in the $(N-1)$-simplex spanned by the affinely independent standardized sources.}

{\emph{Facet normals.} Let $\boldsymbol\alpha_1,\ldots,\boldsymbol\alpha_N$ be the vertices of a nondegenerate simplex in $\mathbb R^{N-1}$. For the facet opposite vertex $n$, choose $j\ne n$ and let $\mathbf P\in\mathbb R^{(N-1)\times(N-2)}$ have columns $\boldsymbol\alpha_i-\boldsymbol\alpha_j$ for $i\notin\{n,j\}$. These independent edges span the facet tangent space. The outward normal direction is
\begin{equation}\label{eq:adcsifacetnormal}
\begin{aligned}
\bm v_n(\boldsymbol\alpha_1,\ldots,\boldsymbol\alpha_N)
&=\bigl(\mathbf I_{N-1}-\mathbf P(\mathbf P^{\mathsf T}\mathbf P)^{-1}\mathbf P^{\mathsf T}\bigr)\\
&\quad\cdot(\boldsymbol\alpha_j-\boldsymbol\alpha_n),
\end{aligned}
\end{equation}
where $\mathbf I_{N-1}$ is the identity of order $N-1$. The projection removes the tangential component of the edge from vertex $n$ to its opposite facet. The tangent projector vanishes for $N=2$.

Use the reduced observations $\mathcal X$ and provisional vertices $\tilde{\boldsymbol\alpha}_k$ from Section~\ref{sec:stage1}. Let $\mathcal R_k^{(n)}$ be the open ball centered at $\tilde{\boldsymbol\alpha}_k$ with radius $r=\tfrac12\min_{1\leq i<j\leq N}\|\tilde{\boldsymbol\alpha}_i-\tilde{\boldsymbol\alpha}_j\|$, where $\|\cdot\|$ is the Euclidean norm. Apply \eqref{eq:adcsifacetnormal} to the provisional vertices to obtain $\tilde{\bf b}_n$. Select the observation $\mathbf p_k^{(n)}$ with the largest outward projection in each ball to refine the facet.
\begin{equation}\label{eq:adcsi-near-facet}
\mathbf p_k^{(n)}\in\arg\max_{\widetilde{\bx}''\in\mathcal X\cap\mathcal R_k^{(n)}}\tilde{\bf b}_n^{\mathsf T}\widetilde{\bx}'',\quad k\ne n.
\end{equation}
Following HyperCSI~\cite{HyperCSI}, use \eqref{eq:adcsifacetnormal} with the affinely independent $\mathbf p_k^{(n)}$ for $k\ne n$ and the data centroid $\mathbf 0_{N-1}$ for $k=n$. With the centroid strictly inside the facet half-space, this gives the outward normal $\hat{\bf b}_n$ used in \eqref{eq:adcsisupport}.}
\vspace{-.3cm}
\section{Implementation Details}\label{app:implementation}
{\blue
\emph{Preprocessing.} CONN 22.a and SPM 12.7771 were used for realignment and unwarping, slice-timing correction, tissue segmentation, and direct normalization to 2 mm isotropic MNI space, followed by 8 mm FWHM Gaussian smoothing~\cite{whitfield2012conn,penny2011statistical,nieto2020handbook}. Denoising regressed five CompCor terms each from white matter and cerebrospinal fluid, 12 motion terms, two session terms, and two trend terms, with simultaneous BOLD band-pass filtering at 0.008-0.09 Hz.

\emph{Baselines.} We used the original MCADNNet architecture\footnote{Original model definition and slice-conversion code: \url{https://github.com/samansarraf/MCADNNet}.} with subject-level majority voting; gICA 3D-VGG used subject-specific maps, pooling stride 2, and reduced dropout; BCGCN used AAL-90 region signals; and STGTN used AAL-116 with edge-node matrix multiplication before average pooling. All four used Adam. Their (epochs, batch size, learning rate) settings were $(30,32,10^{-2})$, $(100,8,10^{-3})$, $(50,32,3\times10^{-4})$, and $(100,4,5\times10^{-4})$, respectively.

\emph{Ablations.} The gICA variants use group-level decomposition in GIFT. The classical MLP head variant uses one MLP per head and retains the final fully connected layers.

\emph{Regional masking [Fig.~\ref{fig:flowAD}(f)].} Using right-hemisphere AAL labels, we paired the precuneus (A) with either the cuneus or the triangular part of the inferior frontal gyrus (B). The Euclidean distances between their centroids in world coordinates were 28.2 and 99.7~mm, respectively. For each held-out Philips subject and each pair, we tested intact inputs and masks for A, B, and their union. Masked voxels were set to zero in all ten source maps, with time courses and weights fixed.

\emph{Attribution.} We estimate expected gradients~\cite{erion2021expected} of the AD logit jointly for the spatial and temporal inputs. Each subject uses 128 Monte Carlo samples with the selected run's training subjects as background. Anatomical mapping retains the top 10\% of nonzero absolute attributions for each source before intersecting the retained voxels with the AAL atlas.
}
\vspace{-.3cm}
\section*{Acknowledgment}We used OpenAI's ChatGPT to assist in revising selected text in the Introduction, Section~III-D, both appendices, and the captions of Figs.~1, 4, and 5, and preparing parts of Fig.~1.

\bibliographystyle{IEEEtran}
\bibliography{ref}

\begin{thebibliography}{10}
\providecommand{\url}[1]{#1}
\csname url@samestyle\endcsname
\providecommand{\newblock}{\relax}
\providecommand{\bibinfo}[2]{#2}
\providecommand{\BIBentrySTDinterwordspacing}{\spaceskip=0pt\relax}
\providecommand{\BIBentryALTinterwordstretchfactor}{4}
\providecommand{\BIBentryALTinterwordspacing}{\spaceskip=\fontdimen2\font plus
\BIBentryALTinterwordstretchfactor\fontdimen3\font minus \fontdimen4\font\relax}
\providecommand{\BIBforeignlanguage}[2]{{%
\expandafter\ifx\csname l@#1\endcsname\relax
\typeout{** WARNING: IEEEtran.bst: No hyphenation pattern has been}%
\typeout{** loaded for the language `#1'. Using the pattern for}%
\typeout{** the default language instead.}%
\else
\language=\csname l@#1\endcsname
\fi
#2}}
\providecommand{\BIBdecl}{\relax}
\BIBdecl

\bibitem{Donanemab}
G.~D. Rabinovici \emph{et~al.}, ``Donanemab: Appropriate use recommendations,'' \emph{The Journal of Prevention of Alzheimer's Disease}, vol.~12, no.~5, p. 100150, 2025.

\bibitem{FDAKisunla2024}
{U.S. Food and Drug Administration}, ``{FDA} approves treatment for adults with {Alzheimer's} disease,'' [Online]. Available: \url{https://www.fda.gov/drugs/news-events-human-drugs/fda-approves-treatment-adults-alzheimers-disease}, 2024.

\bibitem{alzheimers2024facts}
{Alzheimer's Association}, ``2024 {Alzheimer's} disease facts and figures,'' \emph{Alzheimer's \& Dementia}, vol.~20, no.~5, pp. 3708--3821, 2024.

\bibitem{raimondo2021advances}
L.~Raimondo \emph{et~al.}, ``Advances in resting state f{MRI} acquisitions for functional connectomics,'' \emph{Neuroimage}, vol. 243, p. 118503, 2021.

\bibitem{Sheline2010Amyloid}
Y.~I. Sheline \emph{et~al.}, ``Amyloid plaques disrupt resting state default mode network connectivity in cognitively normal elderly,'' \emph{Biological Psychiatry}, vol.~67, no.~6, pp. 584--587, 2010.

\bibitem{damoiseaux2012functional}
J.~S. Damoiseaux, K.~E. Prater, B.~L. Miller, and M.~D. Greicius, ``Functional connectivity tracks clinical deterioration in {A}lzheimer's disease,'' \emph{Neurobiology of Aging}, vol.~33, no.~4, pp. 828--e19, 2012.

\bibitem{palmqvist2017earliestamyloid}
S.~Palmqvist \emph{et~al.}, ``Earliest accumulation of {$\beta$}-amyloid occurs within the default-mode network and concurrently affects brain connectivity,'' \emph{Nature Communications}, vol.~8, p. 1214, 2017.

\bibitem{hahn2019earliestamyloid}
A.~Hahn \emph{et~al.}, ``Association between earliest amyloid uptake and functional connectivity in cognitively unimpaired elderly,'' \emph{Cerebral Cortex}, vol.~29, no.~5, pp. 2173--2182, 2019.

\bibitem{ereira2024early}
S.~Ereira, S.~Waters, A.~Razi, and C.~R. Marshall, ``Early detection of dementia with default-mode network effective connectivity,'' \emph{Nature Mental Health}, vol.~2, no.~7, pp. 787--800, 2024.

\bibitem{sarraf2016deep}
S.~Sarraf and G.~Tofighi, ``Deep learning-based pipeline to recognize {Alzheimer's disease using fMRI} data,'' in \emph{2016 Future Technologies Conference (FTC)}.\hskip 1em plus 0.5em minus 0.4em\relax IEEE, 2016, pp. 816--820.

\bibitem{han2024early}
S.~Han \emph{et~al.}, ``Early prediction of dementia using f{MRI} data with a graph convolutional network approach,'' \emph{Journal of Neural Engineering}, vol.~21, no.~1, p. 016013, 2024.

\bibitem{sarraf2019mcadnnet}
S.~Sarraf, D.~D. Desouza, J.~A. Anderson, and C.~Saverino, ``M{C}{A}{D}{N}{N}et: {R}ecognizing stages of cognitive impairment through efficient convolutional f{MRI} and {MRI} neural network topology models,'' \emph{IEEE Access}, vol.~7, pp. 155\,584--155\,600, 2019.

\bibitem{alorf2022multi}
A.~Alorf and M.~U.~G. Khan, ``Multi-label classification of {A}lzheimer's disease stages from resting-state {fMRI}-based correlation connectivity data and deep learning,'' \emph{Computers in Biology and Medicine}, vol. 151, p. 106240, 2022.

\bibitem{he2024spatiotemporal}
P.~He, Z.~Shi, Y.~Cui, R.~Wang, D.~Wu, and {Alzheimer's Disease Neuroimaging Initiative}, ``A spatiotemporal graph transformer approach for {A}lzheimer’s disease diagnosis with rs-{fMRI},'' \emph{Computers in Biology and Medicine}, vol. 178, p. 108762, 2024.

\bibitem{duc20203d}
N.~T. Duc, S.~Ryu, M.~N.~I. Qureshi, M.~Choi, K.~H. Lee, and B.~Lee, ``3{D}-deep learning based automatic diagnosis of {A}lzheimer’s disease with joint {MMSE} prediction using resting-state {fMRI},'' \emph{Neuroinformatics}, vol.~18, pp. 71--86, 2020.

\bibitem{pang2023geometric}
J.~C. Pang \emph{et~al.}, ``Geometric constraints on human brain function,'' \emph{Nature}, vol. 618, no. 7965, pp. 566--574, 2023.

\bibitem{TMIICA}
C.~Beckmann and S.~Smith, ``Probabilistic independent component analysis for functional magnetic resonance imaging,'' \emph{IEEE Transactions on Medical Imaging}, vol.~23, no.~2, pp. 137--152, 2004.

\bibitem{TMIICA2}
R.~Liao, J.~Krolik, and M.~McKeown, ``An information-theoretic criterion for intrasubject alignment of fmri time series: motion corrected independent component analysis,'' \emph{IEEE Transactions on Medical Imaging}, vol.~24, no.~1, pp. 29--44, 2005.

\bibitem{TMIearly}
T.-E. Kam, H.~Zhang, Z.~Jiao, and D.~Shen, ``Deep learning of static and dynamic brain functional networks for early {MCI} detection,'' \emph{IEEE Transactions on Medical Imaging}, vol.~39, no.~2, pp. 478--487, 2020.

\bibitem{allen2012gicaVariability}
E.~A. Allen, E.~B. Erhardt, Y.~Wei, T.~Eichele, and V.~D. Calhoun, ``Capturing inter-subject variability with group independent component analysis of {fMRI} data: A simulation study,'' \emph{NeuroImage}, vol.~59, no.~4, pp. 4141--4159, 2012.

\bibitem{GQPreskill2018}
J.~Preskill, ``Quantum computing in the {NISQ} era and beyond,'' \emph{Quantum}, vol.~2, p.~79, 2018.

\bibitem{CVXbookCLL2016}
C.-Y. Chi, W.-C. Li, and C.-H. Lin, \emph{Convex Optimization for Signal Processing and Communications: {F}rom Fundamentals to Applications}.\hskip 1em plus 0.5em minus 0.4em\relax Boca Raton, FL, USA: CRC Press, 2017.

\bibitem{MVIE}
C.-H. Lin, R.~Wu, W.-K. Ma, C.-Y. Chi, and Y.~Wang, ``Maximum volume inscribed ellipsoid: {A} new simplex-structured matrix factorization framework via facet enumeration and convex optimization,'' \emph{SIAM Journal on Imaging Sciences}, vol.~11, no.~2, pp. 1651--1679, 2018.

\bibitem{HyperCSI}
C.-H. Lin, C.-Y. Chi, Y.-H. Wang, and T.-H. Chan, ``A fast hyperplane-based minimum-volume enclosing simplex algorithm for blind hyperspectral unmixing,'' \emph{IEEE Transactions on Signal Processing}, vol.~64, no.~8, pp. 1946--1961, 2015.

\bibitem{hu2026systemMatrix}
P.~Hu, X.~Tong, L.~Lin, and L.~V. Wang, ``Data-driven system matrix manipulation enabling fast functional imaging in tomography,'' \emph{IEEE Transactions on Medical Imaging}, vol.~45, no.~3, pp. 906--918, 2026.

\bibitem{SPA}
\BIBentryALTinterwordspacing
S.~Arora \emph{et~al.}, ``A practical algorithm for topic modeling with provable guarantees,'' \emph{arXiv preprint arXiv:1212.4777}, Dec. 2012. [Online]. Available: \url{https://arxiv.org/abs/1212.4777}
\BIBentrySTDinterwordspacing

\bibitem{lin2015identifiability}
C.-H. Lin, W.-K. Ma, W.-C. Li, C.-Y. Chi, and A.~Ambikapathi, ``Identifiability of the simplex volume minimization criterion for blind hyperspectral unmixing: {The} no-pure-pixel case,'' \emph{IEEE Transactions on Geoscience and Remote Sensing}, vol.~53, no.~10, pp. 5530--5546, 2015.

\bibitem{AAA}
C.-H. Lin, A.~Ambikapathi, W.-C. Li, and C.-Y. Chi, ``On the endmember identifiability of {C}raig's criterion for hyperspectral unmixing: {A} statistical analysis for three-source case,'' in \emph{2013 IEEE International Conference on Acoustics, Speech and Signal Processing}, 2013, pp. 2139--2143.

\bibitem{weigold2021encoding}
M.~Weigold, J.~Barzen, F.~Leymann, and M.~Salm, ``Encoding patterns for quantum algorithms,'' \emph{IET Quantum Communication}, vol.~2, no.~4, pp. 141--152, 2021.

\bibitem{ball2021first}
P.~Ball, ``First 100-qubit quantum computer enters crowded race,'' \emph{Nature}, vol. 599, no. 542, pp. 10--38, 2021.

\bibitem{castelvecchi2023ibm}
D.~Castelvecchi, ``{IBM} releases first-ever 1,000-qubit quantum chip,'' \emph{Nature}, vol. 624, no. 7991, pp. 238--238, 2023.

\bibitem{HyperKING}
C.-H. Lin and S.-S. Young, ``Hyper{KING}: {Q}uantum-classical generative adversarial networks for hyperspectral image restoration,'' \emph{IEEE Transactions on Geoscience and Remote Sensing}, vol.~63, pp. 1--19, Apr. 2025.

\bibitem{crooks2020gates}
G.~E. Crooks, \emph{Gates, States, and Circuits}, 2020, [Online]. Available: \url{https://threeplusone.com/pubs/on_gates.pdf}.

\bibitem{nielsen2010quantum}
M.~A. Nielsen and I.~L. Chuang, \emph{Quantum Computation and Quantum Information}.\hskip 1em plus 0.5em minus 0.4em\relax Cambridge, U.K.: Cambridge Univ. Press, 2010.

\bibitem{QUEENG}
C.-H. Lin, T.-H. Lin, and J.~Chanussot, ``Quantum information-empowered graph neural network for hyperspectral change detection,'' \emph{IEEE Transactions on Geoscience and Remote Sensing}, vol.~62, pp. 1--15, Nov. 2024.

\bibitem{QEDNET}
C.-H. Lin, P.-W. Tang, and A.~R. Huete, ``Quantum feature-empowered deep classification for fast mangrove mapping,'' \emph{IEEE Transactions on Geoscience and Remote Sensing}, vol.~63, pp. 1--13, 2025.

\bibitem{SquareMamba}
P.-W. Tang, C.-H. Lin, J.-K. Huang, and A.~R. Huete, ``A quantum-empowered {SPEI} drought forecasting algorithm using spatially aware {M}amba network,'' \emph{IEEE Transactions on Geoscience and Remote Sensing}, vol.~63, pp. 1--18, 2025.

\bibitem{quantumieee}
F.~Fan, Y.~Shi, T.~Guggemos, and X.~X. Zhu, ``Hybrid quantum deep learning with superpixel encoding for {E}arth observation data classification,'' \emph{IEEE Transactions on Neural Networks and Learning Systems}, vol.~36, no.~6, pp. 11\,271--11\,284, 2025.

\bibitem{IWD-QUEEN}
C.-H. Lin, J.-T. Lin, P.-Y. Chiu, S.-P. Chen, and C.~C.~H. Lin, ``Quantum-driven multihead inland waterbody detection with transformer-encoded {CYGNSS} delay-{D}oppler map data,'' \emph{IEEE Transactions on Geoscience and Remote Sensing}, pp. 1--1, 2025.

\bibitem{HyperQUEEN}
C.-H. Lin and Y.-Y. Chen, ``Hyper{QUEEN}: {H}yperspectral quantum deep network for image restoration,'' \emph{IEEE Transactions on Geoscience and Remote Sensing}, vol.~61, pp. 1--20, 2023.

\bibitem{kingma2014adam}
D.~P. Kingma and J.~Ba, ``Adam: {A} method for stochastic optimization,'' in \emph{Proc. International Conference on Learning Representations (ICLR)}, Y.~Bengio and Y.~LeCun, Eds., San Diego, CA, USA, May 7-9, 2015.

\bibitem{CODE}
C.-H. Lin, Y.-C. Lin, and P.-W. Tang, ``{ADMM-ADAM}: {A} new inverse imaging framework blending the advantages of convex optimization and deep learning,'' \emph{IEEE Transactions on Geoscience and Remote Sensing}, vol.~60, pp. 1--16, Sep. 2021.

\bibitem{NCCODE}
C.-H. Lin, S.-H. Huang, T.-H. Lin, and P.-C. Wu, ``Metasurface-empowered snapshot hyperspectral imaging with convex/deep {(CODE)} small-data learning theory,'' \emph{Nature Communications}, vol.~14, no.~1, pp. 1--10, Nov. 2023.

\bibitem{pytorch}
\BIBentryALTinterwordspacing
A.~Paszke \emph{et~al.}, ``Pytorch: {A}n imperative style, high-performance deep learning library,'' 2019. [Online]. Available: \url{https://arxiv.org/abs/1912.01703}
\BIBentrySTDinterwordspacing

\bibitem{pennylane}
V.~Bergholm \emph{et~al.}, ``Pennylane: {A}utomatic differentiation of hybrid quantum-classical computations,'' \emph{arXiv preprint arXiv:1811.04968}, 2018.

\bibitem{brennan1981coefficient}
\BIBentryALTinterwordspacing
R.~L. Brennan and D.~J. Prediger, ``Coefficient kappa: {S}ome uses, misuses, and alternatives,'' \emph{Educational and Psychological Measurement}, vol.~41, pp. 687 -- 699, 1981. [Online]. Available: \url{https://api.semanticscholar.org/CorpusID:122806628}
\BIBentrySTDinterwordspacing

\bibitem{SHAP}
S.~M. Lundberg and S.-I. Lee, ``A unified approach to interpreting model predictions,'' \emph{Advances in Neural Information Processing Systems}, vol.~30, 2017.

\bibitem{KIM201318}
\BIBentryALTinterwordspacing
J.~Kim, Y.-H. Kim, and J.-H. Lee, ``Hippocampus–precuneus functional connectivity as an early sign of {Al}zheimer's disease: {A} preliminary study using structural and functional magnetic resonance imaging data,'' \emph{Brain Research}, vol. 1495, pp. 18--29, 2013. [Online]. Available: \url{https://www.sciencedirect.com/science/article/pii/S0006899312018781}
\BIBentrySTDinterwordspacing

\bibitem{frisch2013memory}
S.~Frisch \emph{et~al.}, ``Dissociating memory networks in early {Alzheimer's} disease and frontotemporal lobar degeneration: A combined study of hypometabolism and atrophy,'' \emph{PLoS ONE}, vol.~8, no.~2, p. e55251, 2013.

\bibitem{ma2025brainclip}
Y.~Ma, Y.~Liu, L.~Chen, G.~Zhu, B.~Chen, and N.~Zheng, ``{BrainCLIP}: Brain representation via {CLIP} for generic natural visual stimulus decoding,'' \emph{IEEE Transactions on Medical Imaging}, vol.~44, no.~10, pp. 3962--3972, 2025.

\bibitem{payette2025feta}
K.~Payette \emph{et~al.}, ``Multi-center fetal brain tissue annotation ({FeTA}) challenge 2022 results,'' \emph{IEEE Transactions on Medical Imaging}, vol.~44, no.~3, pp. 1257--1272, 2025.

\bibitem{whitfield2012conn}
S.~Whitfield-Gabrieli and A.~Nieto-Castanon, ``Conn: {A} functional connectivity toolbox for correlated and anticorrelated brain networks,'' \emph{Brain connectivity}, vol.~2, no.~3, pp. 125--141, 2012.

\bibitem{penny2011statistical}
W.~D. Penny, K.~J. Friston, J.~T. Ashburner, S.~J. Kiebel, and T.~E. Nichols, \emph{Statistical parametric mapping: {T}he analysis of functional brain images}.\hskip 1em plus 0.5em minus 0.4em\relax Elsevier, 2011.

\bibitem{nieto2020handbook}
A.~Nieto-Castanon, \emph{Handbook of functional connectivity magnetic resonance imaging methods in {CONN}}.\hskip 1em plus 0.5em minus 0.4em\relax Hilbert Press, 2020.

\bibitem{erion2021expected}
G.~Erion, J.~D. Janizek, P.~Sturmfels, S.~M. Lundberg, and S.-I. Lee, ``Improving performance of deep learning models with axiomatic attribution priors and expected gradients,'' \emph{Nature Machine Intelligence}, vol.~3, pp. 620--631, 2021.

\end{thebibliography}

\end{document}